\documentclass{optica-article}

\journal{opticajournal} 
\articletype{Research Article}

\usepackage{amsmath,amssymb,amsfonts}
\usepackage{mathrsfs}
\usepackage{booktabs}
\usepackage{float}
\usepackage{color}
\usepackage{xcolor}        
\begin{document}

\title{Spatially tunable measurement-based thermal squeezing and correlations of a levitated nanoparticle}

\author{Jiaming Liu,\authormark{1} Yizhe Lin,\authormark{1} Han Cai,\authormark{1} Cheng Liu,\authormark{1} Nan Li,\authormark{1,4} Chao Meng,\authormark{2,5} and Huizhu Hu\authormark{1,3,6}}

\address{\authormark{1}State Key Laboratory of Extreme Photonics and Instrumentation, College of Optical Science and Engineering, Zhejiang University, Hangzhou, 310027, China\\
\authormark{2}Australian Research Council Centre of Excellence in Quantum Biotechnology, School of Mathematics and Physics, University of Queensland, St Lucia, QLD, Australia\\
\authormark{3}State Key Laboratory of Ocean Sensing, Zhejiang University, Hangzhou, 310027, China\\}
\email{\authormark{4}email: nanli@zju.edu.cn\\
\authormark{5}email: chao.meng@uq.net.au\\
\authormark{6}email: huhuizhu2000@zju.edu.cn}

\begin{abstract*}
Controlling the multidimensional motion of optically levitated nanoparticles offers opportunities for quantum sensing and quantum-state engineering. Recent advances have brought motional control of mechanical states from the thermal to the quantum regime, but extending mechanical squeezing to multiple modes remains challenging. Here we demonstrate measurement-based thermal squeezing of two mechanical modes of a levitated nanoparticle coupled to an optical cavity by coherent scattering. By moving the particle in the cavity standing wave, we tune the relative measurement strengths of the two modes to engineer mechanical states with thermal squeezing and intermode correlations. We further find that both effects weaken as one mechanical mode approaches the ground-state regime, while numerical simulations identify the conditions required for quantum squeezing of both modes and entanglement.
\end{abstract*}
\section{Introduction}\label{sec1}
Levitated optomechanical systems provide a versatile platform for preparing and controlling mechanical quantum states, with potential applications in precision sensing~\cite{monteiroforce2020a,reimannghz2018,hoangtorsional2016b,gosling2024} and tests of fundamental physics~\cite{monteirosearch2020,aggarwalsearching2022,pedernalesenhancing2022,fuchsmeasuring2024a}. A distinctive feature of these systems is the availability of multiple degrees of freedom, including translational center-of-mass (COM) and rotational mechanical modes, enabling multidimensional quantum-state engineering. Advances in the quantum measurement and control of mechanical motion have extended ground-state cooling from individual modes~\cite{delicCoolingLevitatedNanoparticle2020,magrinirealtime2021,tebbenjohannsquantum2021a} to multiple spatial degrees of freedom~\cite{piotrowskisimultaneous2023,kambananoscale2023a,pontinsimultaneous2023,daniahighpurity2025,troyerquantum2026,deplanohigh2025}.

While ground-state cooling reduces motional fluctuations towards the zero-point level, mechanical squeezing provides further control by reducing the uncertainty of one mechanical quadrature below this limit~\cite{wollmanquantum2015, pirkkalainensqueezing2015}, as recently demonstrated in levitated systems~\cite{rossiquantum2024a,kambaquantum2025}. Extending squeezing to multiple motional axes offers potential advantages for sensing forces and impulses in unknown or varying directions~\cite{Marocco2026}, while control over their joint fluctuations provides access to intermode correlations. In the quantum regime, such correlations can give rise to entanglement when they are sufficiently strong relative to the fluctuations of the individual modes~\cite{ockeloenkorppistabilized2018,kotlerdirect2021}.

To extend squeezing and correlation control to multiple mechanical modes, existing approaches often rely on driving protocols tailored to the mechanical frequencies~\cite{Marocco2026,ockeloenkorppiquantum2016,ockeloenkorppistabilized2018,TwoModePhononLaser2026, Pontin2016, Mahboob2014}, potentially increasing experimental complexity as more modes are involved. Continuous measurement offers an alternative route to multimode mechanical-state preparation through a shared measurement record without dedicated squeezing drives for individual modes. For a single harmonic oscillator, sufficiently strong measurement can break the symmetry between the position and momentum quadratures, leading to measurement-based squeezing~\cite{dohertyfeedback1999b,mengmechanical2020,laneconditional2025}. In multimode optomechanical systems, such measurement can further generate correlations between mechanical modes~\cite{mengmeasurementbased2022}. This approach is particularly attractive for levitated particles, where cavity optomechanical coupling provides continuous access to all three orthogonal COM modes of a single particle. Moreover, the relative measurement strengths of different mechanical modes can be tuned by adjusting the particle position or the trap polarization~\cite{Delic2019, Windey2019, piotrowskisimultaneous2023}, offering a flexible route towards multimode quantum-state engineering.

In this work, we demonstrate measurement-based thermal squeezing of two COM modes of a levitated nanoparticle using a shared cavity output record. By moving the particle within the cavity standing wave, we tune the relative measurement strengths of the two modes, enabling control over their thermal squeezing and intermode correlations. We further investigate the evolution of these properties as one mechanical mode approaches the ground-state regime, and use numerical simulations to identify the conditions required for quantum squeezing of both modes and mechanical entanglement.

\section{Results and discussion}\label{sec2}
\subsection{Measurement scheme}\label{subsec1}
\begin{figure}[h]
    \centering
    \includegraphics[width=0.9\textwidth]{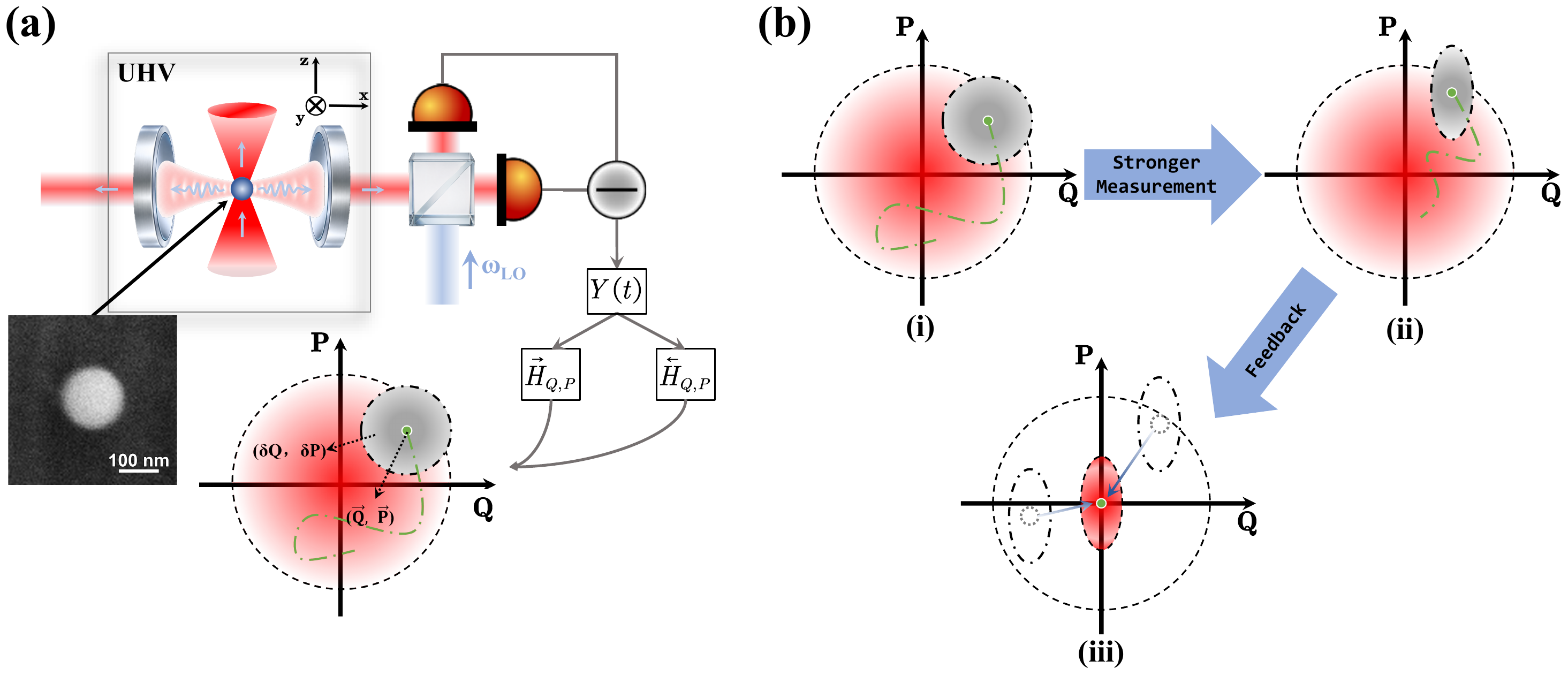}
    \caption{Measurement-based squeezing of a levitated nanoparticle. (\textbf{a}) Experimental setup. A nanoparticle is levitated in vacuum by a tightly focused optical tweezer and coupled to a high-finesse optical cavity via coherent scattering. Homodyne detection of the cavity output provides a record of its motion, from which causal and anti-causal Wiener filters are applied to obtain optimal estimates of the mechanical quadratures \((\overrightarrow{Q},\overrightarrow{P})\) and the conditional state \((\delta Q,\delta P)\).
    (\textbf{b}) Phase-space illustration of measurement-based squeezing. The unconditional state (red) is symmetric, while the conditional state (gray) is nearly symmetric under weak measurement (i) and becomes squeezed under strong measurement (ii). Feedback can stabilize the conditional mean near the phase-space origin, converting conditional squeezing into unconditional squeezing (iii).}
    \label{fig1}
\end{figure}

As shown in Fig.~\ref{fig1}(a), a spherical silica nanoparticle with a diameter of \(150~\mathrm{nm}\) is trapped in a room-temperature vacuum chamber using an optical tweezer (\(\mathrm{NA}=0.82\), tweezer power at the beam waist \(P_{tw}\approx330~\mathrm{mW}\), wavelength \(\lambda=1064~\mathrm{nm}\)). The tweezer beam propagates along the z-axis with its polarization oriented along the y-axis, resulting in three trapping frequencies of \((\Omega_x, \Omega_y, \Omega_z)/2\pi=(253,217,76)\mathrm{kHz}\), the corresponding trap waists are \(w_x=0.51~\mathrm{\mu m}\) and \(w_y=0.65~\mathrm{\mu m}\). The nanoparticle is positioned near the waist of a symmetric two-side Fabry--Perot cavity with finesse \(\mathcal{F}\approx87{,}132\) and a mirror separation of \(L=10.8~\mathrm{mm}\), whose axis is aligned along the \(x\)-axis. The tweezer beam is polarized along the \(y\)-axis to enhance the overlap between the dipole-scattering pattern and the fundamental cavity mode \(\mathrm{TEM}_{00}\), giving rise to a coherent-scattering optomechanical coupling. Because the coherent-scattering signal is generated from this beam, it also serves as the measurement laser for the optomechanical readout. The cavity linewidth is \(\kappa/2\pi=159~\mathrm{kHz}\), and the measurement laser \(\omega_\mathrm{L} \) is red-detuned from the cavity resonance \(\omega_\mathrm{c}\) by \(\Delta=\omega_{\mathrm{c}}-\omega_{\mathrm{L}}=2\pi\times250~\mathrm{kHz}\). The cavity output field leaking from one mirror is collected and interfered with a local oscillator. By locking the relative phase at \(\pi/2\), homodyne detection of the phase quadrature \(Y\) of the cavity field is performed, enabling continuous measurement of the mechanical state of the levitated particle (see Sec.~\ref{sec:experimental_setup} and ~\ref{sec:matrix_model} for details). 

We describe the mechanical state using the dimensionless quadrature vector $\mathbf{r}=(Q,P)^T$, where $Q$ and $P$ denote the position and momentum quadratures, respectively, satisfying $[Q,P]=i$, with each quadrature having a zero-point variance of $1/2$. For a thermally driven harmonic oscillator, equipartition gives a symmetric distribution in the \(Q\)-\(P\) phase space. In a continuous measurement, the measurement record contains information about the mechanical motion together with measurement imprecision noise. The conditional state is then characterized by the estimated trajectory \(\overrightarrow{\mathbf r}\) and the quadrature fluctuations \(\delta\mathbf r=\mathbf r-\overrightarrow{\mathbf r}=(\delta Q,\delta P)^T\). As shown in Fig.~\ref{fig1}(b), when the measurement is slow compared with the mechanical motion, the mechanical rotation averages the measurement over the two quadratures within the rotating-wave approximation (RWA), resulting in an approximately symmetric distribution in the \(\delta Q\)-\(\delta P\) phase space. The RWA breaks down when we collect more information on \(Q\), leading to unequal conditional variances and allowing for measurement-induced squeezing~\cite{mengmechanical2020}. Such conditional squeezing could, in principle, be transferred to the unconditional mechanical state by real-time measurement-based feedback~\cite{rossiobserving2019,winklersteadystate2025}, building on feedback-control techniques that have already enabled ground-state cooling of levitated nanoparticles~\cite{magrinirealtime2021,tebbenjohannsquantum2021a}.

The optical readout contains contributions from the \(x\)-, \(y\)-, and \(z\)-modes through their respective optomechanical couplings, as well as measurement noise. We therefore apply Wiener filters to estimate the conditional variances of each mechanical mode \(j\). The optimal causal and anti-causal Wiener filters yield estimates \( \overrightarrow{\mathbf r_j}=(\overrightarrow{Q}_j,\overrightarrow{P}_j)\) from the past record and \(\overleftarrow{\mathbf r_j}=(\overleftarrow{Q}_j,\overleftarrow{P}_j)\) from the future record (see sec.\ref{sec:state_reconstruction} for details). To quantify the conditional state \(\delta \mathbf r_j\) experimentally, we estimate the conditional variances from the differences between the causal and anti-causal estimates, \(\Delta Q_j=\overrightarrow{Q}_j-\overleftarrow{Q}_j\) and \(\Delta P_j=\overrightarrow{P}_j-\overleftarrow{P}_j\). Their variances \(V_{\Delta Q_j}\) and \(V_{\Delta P_j}\) reflect the corresponding conditional variances \(V_{\delta Q_j}\) and \(V_{\delta P_j}\), which can be extracted using model-derived calibration factors~\cite{rossiobserving2019,mengmeasurementbased2022,hatakeyama2026measurement}, as detailed in Sec.~\ref{sec:state_reconstruction}.

From the conditional variances \(V_{\delta Q_j}\) and \(V_{\delta P_j}\), we quantify conditional thermal squeezing by two quantities: the thermal squeezing ratio \(R_j=V_{\delta P_j}/V_{\delta Q_j}\) and the conditional position variance normalized to the thermal variance \(S_j=V_{\delta Q_j}/V_\mathrm{th}^j\)~\cite{Rashid2016ThermalSqueezed,mengmeasurementbased2022}. For a mechanical oscillator in a thermal state, the thermal variance is defined as \(V_\mathrm{th}^j=n_j+1/2\), where \(n_j\) is the unconditional phonon occupation of mode \(j\). In our analysis, conditional thermal squeezing is identified by \(R_j>1\) and \(S_j<1\), indicating quadrature asymmetry and a measurement-induced reduction of the position variance below the thermal level.

The role of measurement strength can be understood by analogy with the single-mode result for a high-\(Q\) oscillator in the strong-measurement limit~\cite{mengenhancement},
\begin{equation}
    V_{\delta \mathbf{r}}
    \simeq
    \sqrt{\frac{n_\mathrm{tot}}{2\eta C}}
    \begin{pmatrix}
        \Omega/\Omega_{\mathrm{meas}} & 1/\sqrt{2}\\
        1/\sqrt{2} & \Omega_{\mathrm{meas}}/\Omega
    \end{pmatrix},
\end{equation}
here \(\Omega_{\mathrm{meas}}=(16\eta Cn_{\mathrm{tot}}\Gamma^2\Omega^2)^{1/4}\) is the characteristic measurement frequency~\cite{mengmechanical2020}, where \(C=4g^2/(\kappa\Gamma)\) is the optomechanical cooperativity, \(\eta\) is the detection efficiency, and \(n_{\mathrm{tot}}=n_{\mathrm{th}}+C+1/2\) is the effective total occupation. The parameters \(g\), \(\Gamma\), and \(\Omega\) denote the optomechanical coupling rate, mechanical linewidth, and mechanical frequency, respectively. The diagonal elements of the covariance matrix give
$R \simeq (\Omega_{\mathrm{meas}}/\Omega)^2$, showing that a larger characteristic measurement frequency relative to the mechanical frequency leads to a higher thermal squeezing ratio.

\subsection{Measurement-based thermal squeezing of two mechanical modes}\label{subsec2}

\begin{figure}[h]
\centering
\includegraphics[width=0.8\textwidth]{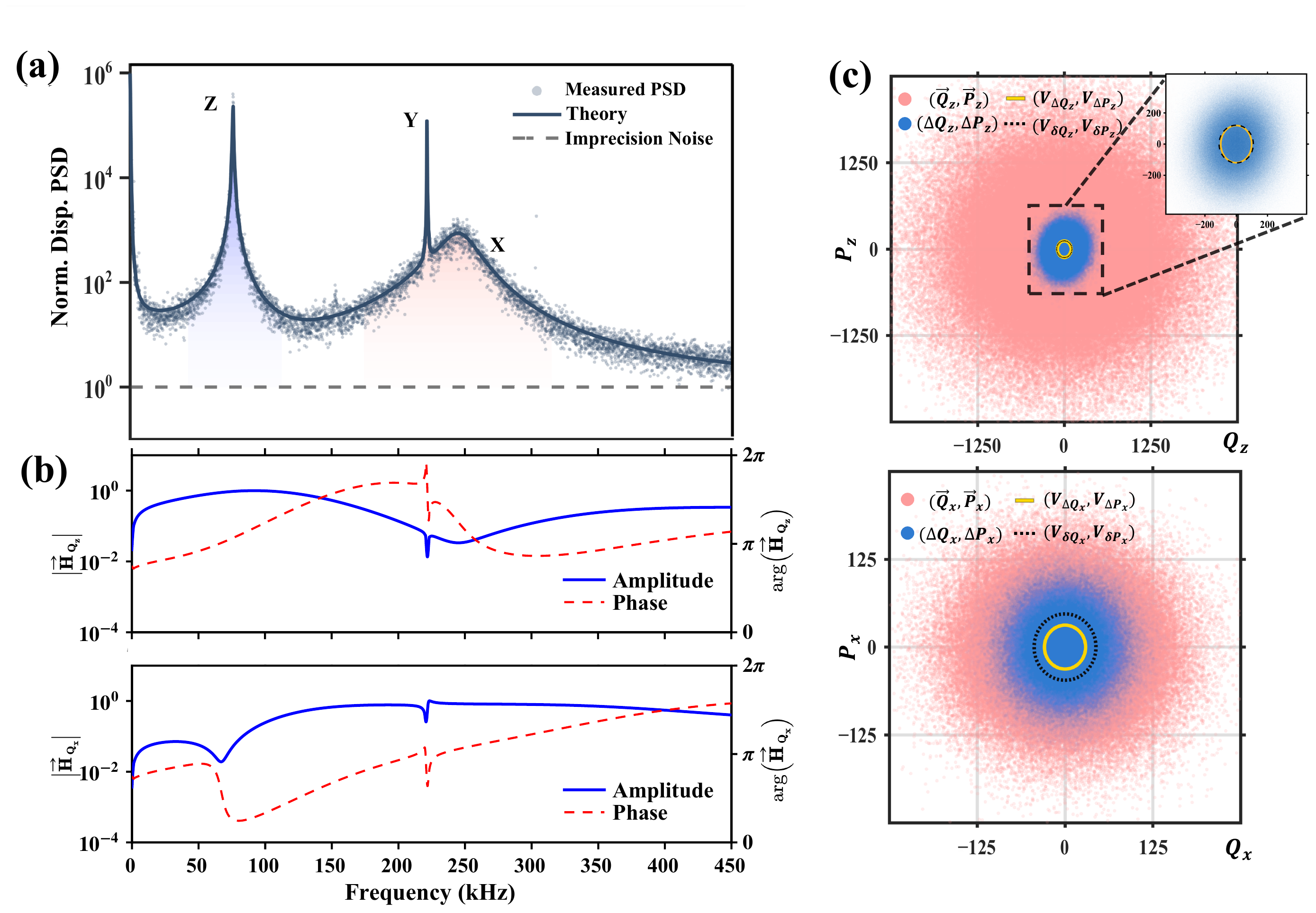}
\caption{Conditional squeezing of the \(x\) and \(z\) modes. 
(\textbf{a}) Normalized displacement power spectral density of the homodyne signal. Blue points denote experimental data, the solid curve the fit, and the black dashed line the imprecision noise floor. Blue and red shading indicate contributions of the z- and x-mode, respectively. 
(\textbf{b}) Causal Wiener filters for the z-motion (top) and x-motion (bottom), with amplitude responses (blue solid) and phase responses (red dashed). 
(\textbf{c}) Phase-space distributions of causal estimates (red) and relative estimates (blue) for the z-motion (top) and x-motion (bottom). Yellow solid and black dashed contours denote relative-estimate and calibrated conditional variances, respectively.}\label{fig2}
\end{figure}

In our coherent-scattering cavity configuration, the homodyne signal carries information about three translational modes of the levitated particle through their optomechanical couplings. To keep its motion within the linear trapping regime, consistent with the assumptions of our linear dynamical model, we reduce the gas pressure to \(3.9\times10^{-3}~\mathrm{mbar}\) and operate the cavity at red detuning with sideband cooling.

Figure~\ref{fig2}(a) shows the displacement power spectral density of the homodyne record, normalized to the imprecision noise floor, in which the \(x\)-, \(y\)-, and \(z\)-modes are resolved. Their appearance confirms that motional information from three mechanical modes is encoded in the same optical record. Using independently measured system parameters \(\kappa\), \(\Delta\) and the detection efficiency \(\eta=0.078\), we fit the spectrum to obtain the optomechanical coupling rates \((g_x,g_y,g_z)/2\pi=(34.3,1.9,11.6)~\mathrm{kHz}\), the effective mechanical frequencies \((\Omega_x,\Omega_y,\Omega_z)/2\pi=(244.5,221.8,77.9)~\mathrm{kHz}\), and the effective mechanical linewidths \((\Gamma_x^\mathrm{eff},\Gamma_y^\mathrm{eff},\Gamma_z^\mathrm{eff})/2\pi=(26.4,0.3,0.6)~\mathrm{kHz}\). Because the \(x\)- and \(z\)-modes couple much more strongly to the cavity than the \(y\)-mode, we therefore focus on these two modes in this paper. The idealized single-mode expression for the characteristic measurement frequency \(\Omega_{\mathrm{meas},j}\) introduced above gives \((\Omega_{\mathrm{meas},x},\Omega_{\mathrm{meas},z})/2\pi\approx(0.50,0.32)~\mathrm{MHz}\) larger than \((\Omega_{x},\Omega_{z})/2\pi\), indicating appreciable measurement strength for both modes.

Using the fitted parameters and Eq.\ref{eq:wiener_filters} in Sec.\ref{sec:state_reconstruction}, we construct the Wiener filters shown in Fig.~\ref{fig2}(b) to estimate the conditional variances of the selected \(x\)- and \(z\)-modes (see Sec.~\ref{sec:state_reconstruction}). The resulting dimensionless conditional variances are
\begin{equation}
\begin{aligned}
V_{\delta Q_x}&=1933, \qquad V_{\delta P_x}=2220,\\
V_{\delta Q_z}&=12130,\qquad V_{\delta P_z}=14880.
\end{aligned}
\end{equation}
Figure~\ref{fig2}(c) shows the conditional variances of \(x\)- and \(z\)-modes, both modes are thermally squeezed. The \(x\)-mode shows a normalized conditional variance of approximately \(S_{x}=0.265\pm0.052\) with a thermal squeezing ratio \(R_x=1.147\pm0.003\), whereas the \(z\)-mode exhibits a lower value of approximately \(S_{z}=0.015\pm0.003\), with \(R_z=1.224\pm0.015\) (The uncertainties of the conditional variances and squeezing ratios are evaluated using Monte Carlo propagation, as detailed in the sec.~\ref{sec:uncertainty}).  These results demonstrate measurement-induced thermal squeezing of both modes using a single cavity output record.

\subsection{Position-dependent tuning of conditional thermal squeezing and intermode correlations}\label{subsec3}
\begin{figure}[t]
\centering
\includegraphics[width=0.8\textwidth]{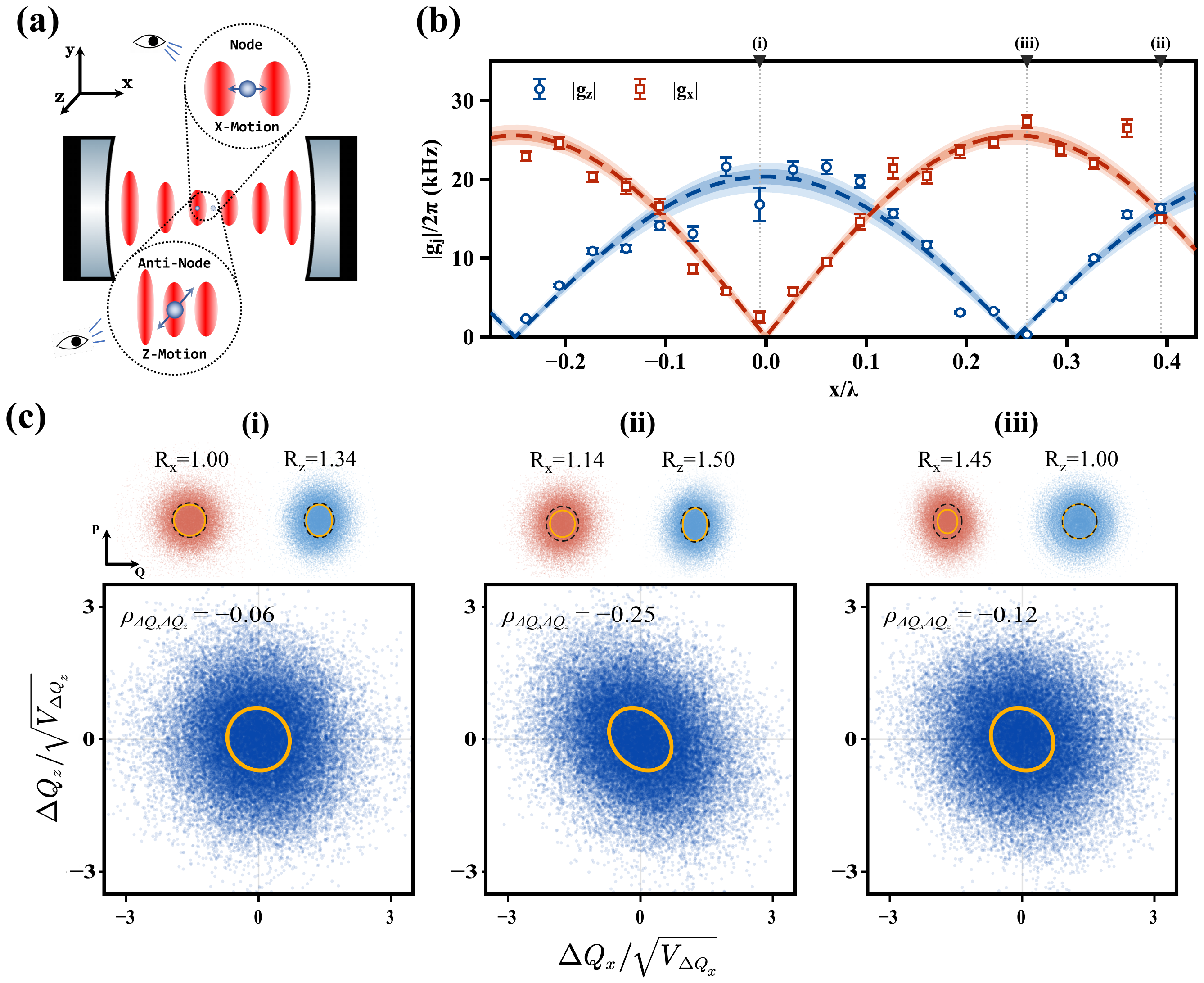}
\caption{Position-dependent tuning of conditional thermal squeezing and intermode correlations.
(\textbf{a}) Schematic of the position-dependent optomechanical coupling. Near a node (antinode), the cavity readout is predominantly sensitive to the \(x\)-mode (\(z\)-mode) motion.
(\textbf{b}) Measured coupling rates \(\lvert g_x\rvert\) and \(\lvert g_z\rvert\) versus particle position, with fitted curves and representative points (i)--(iii).
(\textbf{c}) Relative-estimate distributions at \(\lvert g_x/g_z\rvert=0.15\)(i), \(0.92\)(ii), and \(91\)(iii). Upper row: \(x\)-mode (red) and \(z\)-mode distributions (blue), with their thermal squeezing ratios \(R_x\) and \(R_z\). Yellow solid and black dashed contours denote relative-estimate and calibrated conditional variances, respectively. Lower row: normalized joint distributions of \(\Delta Q_x\) and \(\Delta Q_z\),  with yellow covariance ellipses and labeled correlation coefficients \(\rho_{\Delta Q_x\Delta Q_z}\).
\label{fig3}}
\end{figure}

The position of the particle within the cavity standing wave affects the coupling rates of the two mechanical modes. In our system, the coupling rates \((g_x,g_z)\) are given by\cite{Delic2019}
\begin{equation}
g_x(x_0)=E_{\mathrm d}k x_{\mathrm{zpf}}\sin(kx_0),
\qquad
g_z(x_0)=E_{\mathrm d}(k-z_R^{-1})z_{\mathrm{zpf}}\cos(kx_0),
\label{eq:position_dependent_couplings}
\end{equation}
where \(E_{\mathrm d}\propto\sqrt{P_{tw}}\) is the coherent-scattering driving rate, \(z_R\) is the tweezer Rayleigh range, \(k\) is the wave number, \(x_{\mathrm{zpf}}=\sqrt{\hbar/(2m\Omega_x)}\) and \(z_{\mathrm{zpf}}=\sqrt{\hbar/(2m\Omega_z)}\) are the zero-point fluctuations. The distinct dependences on particle position arise because the \(x\)-motion couples through the standing-wave gradient, whereas the \(z\)-motion couples through the local cavity-field amplitude (see \ref{sec:matrix_model} for details). Moving the particle therefore changes the relative contributions of \(Q_x\) and \(Q_z\) to the homodyne signal, allowing the measurement signal to be dominated by either of the modes, as can also be seen from Eq.(\ref{eq:opt_langevin}) in sec. \ref{sec:matrix_model}. For each particle position, the coupling rates \(g_x\) and \(g_z\) determine the amount of information contained in the measurement record of the two mechanical modes. Figure~\ref{fig3}(b) shows the measured coupling rates as the particle is moved over approximately half a wavelength of the cavity standing wave. We select three representative operating points with \(z\)-dominated, near-balanced, and \(x\)-dominated coupling. Their relative-estimate distributions and calibrated conditional variances are shown in the upper row of Fig.~\ref{fig3}(c). 

Physically, the conditional state of each mode is determined by the competition between information acquired from optical readout and noise introduced by thermal environment and backaction, as well as the background thermal noise from other modes and shot noise. At point (i), \(g_z\) is approximately 7 times stronger than \(g_x\), making the measurement record dominated by information about \(Q_z\), while the contribution from the \(x\)-mode constitutes a relatively weak background when estimating the \(z\)-mode. The resulting high signal-to-noise ratio allows information about \(Q_z\) to be acquired on a timescale comparable to the mechanical rotation, breaking the rotating-wave approximation and producing a thermally squeezed conditional state~\cite{mengmechanical2020}. Conversely, the weak imprint of the \(x\)-mode is masked by the larger \(z\)-mode contribution, suppressing its conditional squeezing. At point (iii), where \(g_x\)is approximately 91 times stronger than \(g_z\), the roles of the two modes are reversed and the conditional squeezing shifts from the \(z\)-mode to the \(x\)-mode. Moving the particle in the cavity standing wave therefore shifts the balance of information extracted about the two modes from the common optical record, allowing the particle position to be tuned to control the conditional squeezing of a selected mechanical mode. At point (ii), where $|g_x|\approx|g_z|$, both modes contribute appreciably to the same optical record and exhibit conditional thermal squeezing. Notably, the \(z\)-mode at point (ii) exhibits a larger thermal squeezing ratio than the \(x\)-mode at point (iii), despite its weaker optomechanical coupling. This can be understood from the lower mechanical frequency of the \(z\)-mode, which gives a larger normalized characteristic measurement frequency \((\Omega_{\mathrm{meas},z}/\Omega_z=5.3\) versus \(\Omega_{\mathrm{meas},x}/\Omega_x=3.2)\) within the single-mode approximation. Moreover, for the \(z\)-mode, point (i) exhibits weaker squeezing than point (ii), despite its larger normalized measurement frequency of \(5.8\). This difference arises from the stronger phase-noise contribution near the cavity antinode, where additional noise in the optical readout weakens the thermal squeezing~\cite{Delic2019}.

Beyond the thermal squeezing, the shared measurement also generates correlations between the two mechanical modes, which we characterize using the joint distribution of the relative estimates. We quantify the position correlation as
\begin{equation}
\rho_{\Delta Q_x\Delta Q_z}
=
\frac{\operatorname{Cov}(\Delta Q_x,\Delta Q_z)}
{\sqrt{V_{\Delta Q_x}V_{\Delta Q_z}}}.
\end{equation}
The lower row of Fig.~\ref{fig3}(c) shows the normalized joint relative-estimate distributions of \(\Delta Q_x\) and \(\Delta Q_z\) at the three representative operating points. At points (i) and (iii), where one mode dominates the measurement, the normalized joint distributions are nearly symmetric and the correlation \(\rho_{\Delta Q_x \Delta Q_z}\) is weak. At the near-balanced point (ii), both modes contribute appreciably to the same homodyne record, resulting in a stronger measurement-induced intermode correlation~\cite{mengmeasurementbased2022}. To characterize the asymmetry of the joint fluctuations, we define the normalized relative estimates \(q_j=\Delta Q_j/\sqrt{V_{\Delta Q_j}}\) for \(j\in\{x,z\}\). The resulting two-mode thermomechanical squeezing ratio \(R_{\mathrm{tms}}=V_{q_x-q_z}/V_{q_x+q_z}\) reaches approximately 1.6 at point (ii)~\cite{TwoModePhononLaser2026,ockeloenkorppiquantum2016}.

The observed thermal squeezing and intermode correlations motivate extending measurement-based control towards the quantum regime~\cite{mikigenerating2023}. Simultaneous quantum squeezing requires reducing a quadrature variance of each mode below the zero-point level, whereas mechanical entanglement requires sufficiently strong intermode correlations relative to the variances of each mode, as quantified by the positive-partial-transpose (PPT) criterion~\cite{Simon2000}. In the following section, we investigate the approach to the quantum regime experimentally and use numerical simulations to identify the conditions for quantum squeezing of both modes and entanglement.

\subsection{Conditional states towards the quantum regime}\label{subsec4}
\begin{figure}[H]
\centering
 \includegraphics[width=0.8\textwidth]{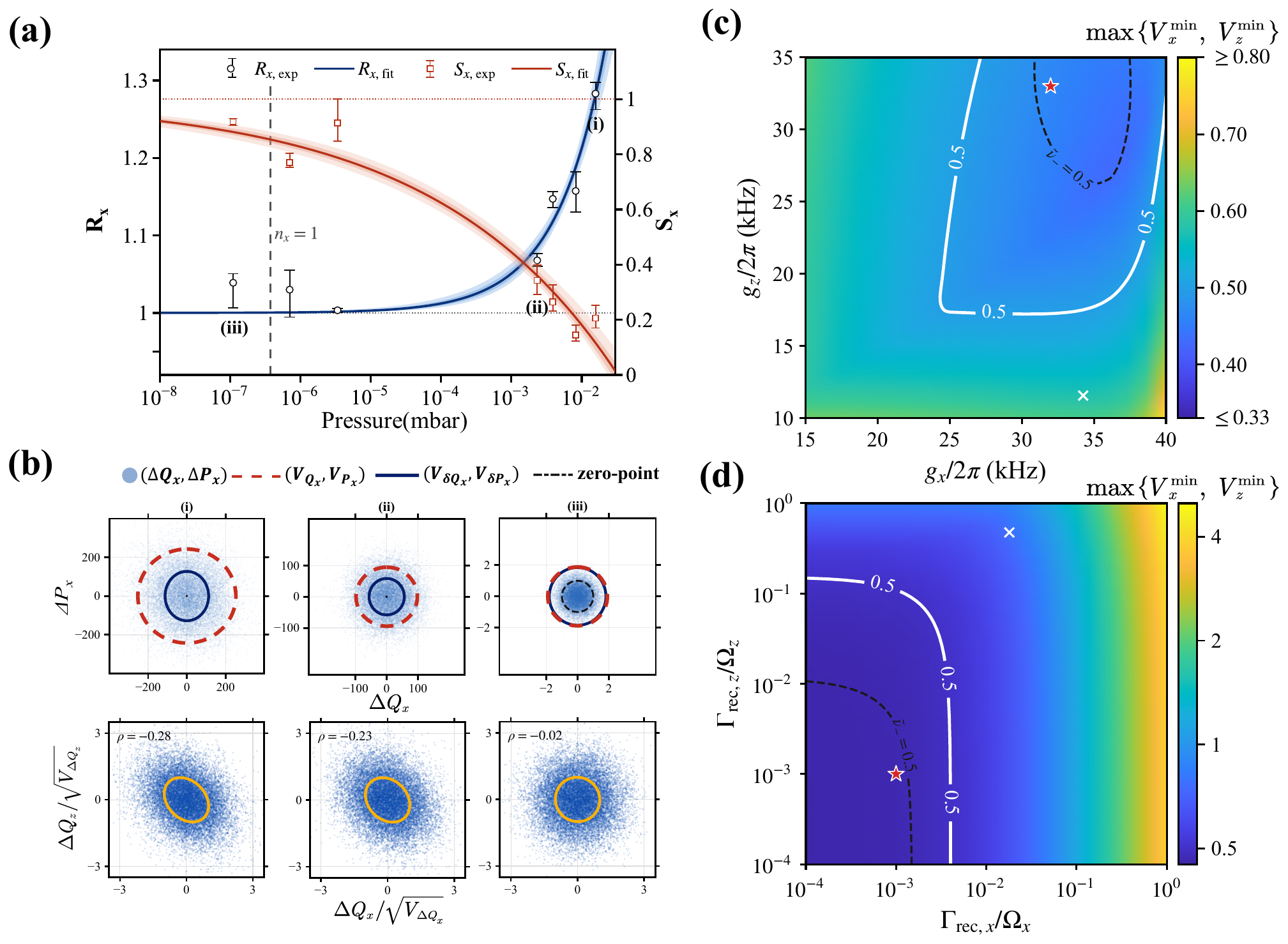}
 \caption{Conditional-state evolution towards the quantum regime.
(\textbf{a}) Thermal squeezing ratio \(R_x\) and normalized conditional position variance \(S_x\) versus gas pressure. Circles and squares show the experimental data, and solid curves show the corresponding fits. The horizontal dotted lines mark \(R_x=1\) and \(S_x=1\), while the vertical dashed line indicates the estimated \(n_x=1\) pressure. Points (i)--(iii) correspond to panel~\textbf{b}.
(\textbf{b}) Relative-estimate distributions at points (i)--(iii). Upper row: \((\Delta Q_x,\Delta P_x)\) distributions of the \(x\)-mode, with red dashed, blue solid, and black dash-dotted contours denoting unconditional, calibrated conditional, and zero-point variances, respectively. Lower row: joint distributions of \(\Delta Q_x\) and \(\Delta Q_z\) normalized by their respective standard deviation, with yellow covariance ellipses and labeled correlation coefficients \(\rho_{\Delta Q_x\Delta Q_z}\).
(\textbf{c},\textbf{d}) Simulated regimes for conditional quantum squeezing of both modes and entanglement, at \(p=10^{-9}\,\mathrm{mbar}\) and \(\eta=1\). The color scale shows
\(V_w=\max(V_x^{\min},V_z^{\min})\), with \(V_j^{\min}\) the minimum conditional quadrature variance. White and black dashed contours mark \(V_w=0.5\) and the PPT threshold \(\tilde{\nu}_{-}=0.5\), respectively.
Panel \textbf{c}: coupling scan at \(\Gamma_{\mathrm{rec},j}/\Omega_j=10^{-3}\); \textbf{d}: normalized recoil-heating scan at \((g_x,g_z)/2\pi=(32,33)\,\mathrm{kHz}\). Red stars mark the target operating point; white crosses show the experimental parameters from Sec.~\ref{subsec2}.
\label{fig4}}
\end{figure}

As squeezing and entanglement require low phonon occupations of the mechanical states, we first decrease the pressure to reduce the thermal decoherence and see how the mechanical state evolves. The unconditional state becomes progressively colder with decreasing pressure, and in the highest-vacuum data set the estimated \(x\)-mode occupation reaches \(n_x=0.48\pm0.23\), placing the mode in the ground-state regime (see sec.\ref{sec:phonon_calibration} for details). Figures~\ref{fig4}(a,b) show that, over the same pressure range, the thermal squeezing ratio \(R_x\) and the normalized conditional position variance \(S_x\) approach unity, while the intermode correlations tend towards zero. These trends indicate that reducing thermal decoherence alone does not enhance measurement-induced conditional squeezing and intermode correlations, further optimization of experimental parameters is therefore needed to reach the quantum regime.

We next use the theoretical model in Sec.~\ref{sec:matrix_model} to identify the parameter regime in which conditional quantum squeezing and two-mode entanglement become accessible. We first assume a lower gas pressure of \(p=10^{-9}\,\mathrm{mbar}\), together with shot-noise-limited homodyne detection at unit detection efficiency, \(\eta=1\), and set \(g_y=0\). To facilitate measurement-induced squeezing beyond RWA, we reduce the mechanical frequencies from \((\Omega_x,\Omega_z)/2\pi=(245,78)~\mathrm{kHz}\) to \((\Omega_x,\Omega_z)/2\pi=(59,26)~\mathrm{kHz}\). The cavity detuning is then adjusted
accordingly to \(\Delta/2\pi=156~\mathrm{kHz}\) to accommodate the shifted mechanical resonances. For each mode \(j\in\{x,z\}\), we denote the minimum conditional quadrature variance by \(V_j^{\min}\) and define 
\begin{equation}
    V_w=\max\left(V_x^{\min},V_z^{\min}\right).
\end{equation}
With the zero-point variance normalized to \(0.5\), \(V_w<0.5\) requires both modes to be conditionally squeezed below the zero-point level. Independently, entanglement is identified by the PPT criterion, \(\tilde{\nu}_{-}<0.5\), where \(\tilde{\nu}_{-}\) is the minimum symplectic eigenvalue of the partially transposed conditional covariance matrix.

Figures~\ref{fig4}(c,d) map the conditions for conditional quantum squeezing and entanglement as functions of the optomechanical coupling and recoil-heating rates. The results show that accessing the quantum regime requires sufficiently strong coupling to both mechanical modes while keeping recoil heating low in both directions. The white \(V_w=0.5\) and black dashed \(\tilde{\nu}_{-}=0.5\) contours do not generally coincide, reflecting the distinct requirements for simultaneous conditional quantum squeezing and entanglement. At the target operating point marked by the red stars, the model predicts \(V_x^{\min}=0.465\), \(V_z^{\min}=0.365\), and \(\tilde{\nu}_{-}=0.498\). Thus, both mechanical modes are squeezed below the zero-point variance while the joint conditional state satisfies the PPT entanglement criterion.

By comparison, the parameters inferred from the present experiment remain outside these quantum regimes. Reaching the target region requires stronger optomechanical coupling to both modes together with substantially reduced recoil heating. The lower mechanical frequencies assumed in the simulations could be realized using photon-efficient trapping with a suitably engineered trapping field~\cite{Butaite2024PhotonEfficient, Kleine2025WavefrontShaping}, while a redesigned cavity could maintain strong optomechanical coupling at the reduced trapping power. Together with improved detection efficiency, these improvements would move the system from the conditional thermal squeezing and correlations demonstrated here towards conditional quantum squeezing and entanglement.

\section{Conclusion}\label{sec13}
In this work, we demonstrated that position-dependent coherent-scattering coupling enables selective thermal squeezing of either of two mechanical modes or simultaneous squeezing of both modes, with strong intermode correlations observed at comparable coupling strengths. The ability to control mechanical fluctuations and correlations across different spatial degrees of freedom provides greater flexibility in multimode mechanical-state engineering. Our work extends measurement-based multimode state preparation to spatially tunable conditional-state engineering in levitated systems, while offering an alternative to conventional driving-based approaches for multimode squeezing control. However, both squeezing and intermode correlations weaken as the \(x\) mode approaches its ground state, our numerical results suggest that lower mechanical frequencies, stronger optomechanical coupling, reduced recoil heating, and improved detection efficiency could enable the preparation of nonclassical multimode mechanical states, opening up opportunities for multidimensional quantum-enhanced sensing.

\section{Methods}\label{sec:methods}


\subsection{Experimental setup}\label{sec:experimental_setup}
\begin{figure}[h]
\centering
\includegraphics[width=0.9\textwidth]{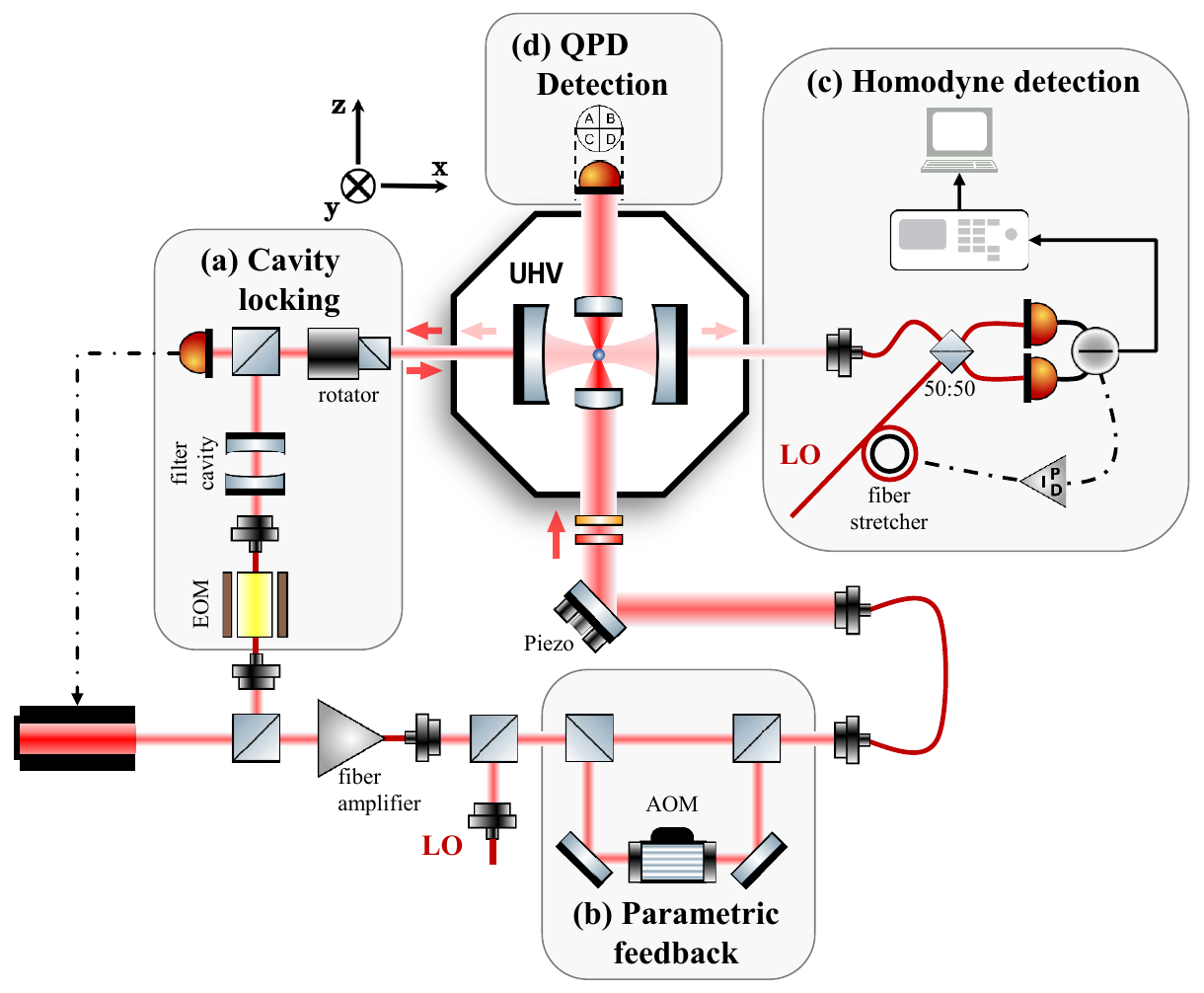}
\caption{Detailed optical setup. The laser is amplified and divided into paths for cavity locking, optical trapping, homodyne detection, and parametric feedback.
(\textbf{a}) Cavity-locking path. A small fraction of the laser is frequency shifted by an electro-optic modulator (EOM) and used for Pound-Drever-Hall (PDH) locking. The tweezer-cavity detuning is controlled by the EOM drive frequency.
(\textbf{b}) Parametric-feedback path. A frequency-shifted beam generated by an acousto-optic modulator (AOM) is combined with the trapping beam and used for feedback cooling and heating-rate measurements.
(\textbf{c}) Homodyne-detection path. The cavity output field interferes with a local oscillator (LO) on a 50:50 fiber coupler. A fiber stretcher stabilizes the homodyne phase at \(\pi/2\), enabling phase-quadrature detection.
(\textbf{d}) Quadrant photodiode (QPD) detection path. The transmitted tweezer light is collected after the trap and used to monitor the particle motion along the three spatial axes.}
\label{fig5}
\end{figure}

The optical setup is shown in Fig.~\ref{fig5}. Light from an ultra-narrow-linewidth laser (Coherent, Mephisto) is divided into several paths. A small fraction is used to lock the optical cavity, as shown in Fig.~\ref{fig5}a. The remaining light is amplified to \(5~\mathrm{W}\) by a fiber amplifier (Precilasers, FA-SF-1064-5-CW). After amplification, the light is divided into three main paths: the optical tweezer, the local oscillator (LO) for homodyne detection, and the parametric-feedback beam.

The tweezer beam is spatially filtered and enlarged by a polarization-maintaining fiber. Its polarization is set with wave plates to be linear and perpendicular to the cavity axis, which enhances dipole scattering into the cavity mode. The beam fills an objective with a clear aperture of \(5.6~\mathrm{mm}\), a numerical aperture of \(0.82\), and an effective focal length of \(3.16~\mathrm{mm}\). For a \(150~\mathrm{nm}\)-diameter nanosphere, the trap power is \(P=330~\mathrm{mW}\). The corresponding trap waists are \(w_x=0.51~\mathrm{\mu m}\) and \(w_y=0.65~\mathrm{\mu m}\).

The nanoparticle is trapped inside a high-finesse Fabry--Perot cavity and positioned near a node of the cavity field. The cavity mirrors have an intensity reflectivity of \(R\geq0.99994\) (Layertec) and a radius of curvature of \(10~\mathrm{mm}\). The measured free spectral range is \(\Delta v_\mathrm{FSR}=13.854~\mathrm{GHz}\), and the finesse is \(\mathcal{F}\approx87{,}132\). These values correspond to a cavity linewidth of \(\kappa/2\pi=159~\mathrm{kHz}\). The calculated cavity waist is \(w_{\mathrm{cav}}=42.8~\mathrm{\mu m}\).

The laser is locked to the cavity using the Pound-Drever-Hall scheme. An electro-optic modulator (iXblue, NIR-MPZ-LN-10-LVP) generates sidebands at \(6~\mathrm{MHz}\). The locking beam is shifted by approximately one free spectral range relative to the trapping light by a low-phase-noise signal generator(Rohde\&Schwarz, SMA100B). This configuration allows the detuning between the tweezer and the cavity resonance to be controlled through the EOM drive frequency, while reducing interference between the locking field and the cooling light.

Particle motion is measured with homodyne detection of the cavity output field. The output from one cavity mirror is combined with an LO beam of power \(P_{\mathrm{LO}}=0.5~\mathrm{mW}\) using a 50:50 fiber coupler (LBTEK, \(2\times2\) PMC-1064-50-FA). The balanced output is detected by a balanced photodiode (Thorlabs, PDB425C-AC). A fiber stretcher in the LO path stabilizes the homodyne phase at \(\pi/2\), so that the detected signal is dominated by the phase quadrature carrying the particle-position information.

The transmitted tweezer beam is also collected after the trap using a low-numerical-aperture aspheric lens (Thorlabs, 354280-1064). This beam is sent to a quadrant photodiode (QPD) to monitor the particle motion along the \(x\), \(y\), and \(z\) axes, as shown in Fig.~\ref{fig5}d. For heating-rate measurements, three lock-in amplifiers (Zurich Instruments, MFLI) demodulate the QPD signals at the three mechanical frequencies. The demodulated harmonic signals are phase adjusted, summed, and sent to a radio-frequency switch (Mini-Circuits, ZASWA-2-50DRA+). The switch drives an acousto-optic modulator (G\&H, 3080), producing periodic cooling and heating intervals for the measurement described in Sec.~\ref{sec:phonon_calibration}.
\subsection{Theoretical model}\label{sec:matrix_model}

We model the experiment as a linear continuous measurement of the nanoparticle motion by the output phase quadrature of the cavity field. The dimensionless mechanical quadratures are denoted by \((\hat Q_j,\hat P_j)\), with \(j=x,y,z\), and the intracavity optical quadratures by \((\hat X,\hat Y)\). They obey \([\hat Q_i,\hat P_j]=i\delta_{ij}\) and \([\hat X,\hat Y]=i\). In a frame rotating at the tweezer frequency, the coherent part of the linearized Hamiltonian is
\begin{equation}\label{eq:linearized_hamiltonian}
\frac{\hat H}{\hbar}
=
\frac{\Delta}{2}\left(\hat X^2+\hat Y^2\right)
+
\sum_{j=x,y,z}
\frac{\Omega_j}{2}
\left(\hat Q_j^2+\hat P_j^2\right)
+
2g_x\hat X\hat Q_x
+
2g_y\hat X\hat Q_y
+
2g_z\hat Y\hat Q_z .
\end{equation}
Here \(\Delta=\omega_c-\omega_L\) is the detuning between the cavity resonance and the tweezer, and \(g_j\) is the linear coherent-scattering coupling rate for mode \(j\). The form of the interaction terms reflects the standing-wave geometry: the transverse \(x\) and \(y\) motions couple to the optical amplitude quadrature \(\hat X\), whereas the axial \(z\) motion couples to the optical phase quadrature \(\hat Y\). Including mechanical damping, optical loss, gas-noise forces, and unobserved recoil heating gives the Langevin equations
\begin{equation}\label{eq:mech_langevin}
\begin{aligned}
\dot{\hat Q}_x &= \Omega_x \hat P_x, \\
\dot{\hat P}_x
&= -\Omega_x \hat Q_x
-\Gamma_x \hat P_x
-2g_x \hat X
+\sqrt{2\Gamma_x}\,\hat P_{\mathrm{in}}^x
+\sqrt{4\Gamma_{\mathrm{rec}}^x}\,\hat P_{\mathrm{rec}}^x, \\
\dot{\hat Q}_y &= \Omega_y \hat P_y, \\
\dot{\hat P}_y
&= -\Omega_y \hat Q_y
-\Gamma_y \hat P_y
-2g_y \hat X
+\sqrt{2\Gamma_y}\,\hat P_{\mathrm{in}}^y
+\sqrt{4\Gamma_{\mathrm{rec}}^y}\,\hat P_{\mathrm{rec}}^y, \\
\dot{\hat Q}_z &= \Omega_z \hat P_z, \\
\dot{\hat P}_z
&= -\Omega_z \hat Q_z
-\Gamma_z \hat P_z
-2g_z \hat Y
+\sqrt{2\Gamma_z}\,\hat P_{\mathrm{in}}^z
+\sqrt{4\Gamma_{\mathrm{rec}}^z}\,\hat P_{\mathrm{rec}}^z .
\end{aligned}
\end{equation}
Here \(\Omega_j\) and \(\Gamma_j\) are the mechanical frequency and linewidth of mode \(j\). The force noises \(\hat P_{\mathrm{in}}^j\) arise from background gas collisions and have symmetrized spectra \(S_{P_{\mathrm{in}}^jP_{\mathrm{in}}^j}=\bar n_\mathrm{th,j}+1/2\). The recoil terms describe momentum diffusion from tweezer photons scattered into unobserved free-space modes. We define \(\Gamma_{\mathrm{rec}}^j\) as the phonon-number growth rate of mode \(j\) due to this unobserved recoil heating. With \(S_{P_{\mathrm{rec}}^jP_{\mathrm{rec}}^j}=1/2\), the force-noise spectrum is \(2\Gamma_{\mathrm{rec}}^j\), giving \(d\bar n_j/dt=\Gamma_{\mathrm{rec}}^j\). The small component of scattered light collected by the cavity is not included in this independent recoil channel, but is contained in the coherent-scattering optomechanical coupling and the measured cavity output field. The optical quadratures satisfy
\begin{equation}\label{eq:opt_langevin}
\begin{aligned}
\dot{\hat X}
&=
-\frac{\kappa}{2}\hat X
+\Delta \hat Y
+2g_z \hat Q_z
+\sqrt{\kappa_{\mathrm{scatt}}}\,\hat X_{\mathrm{tw}}
+\sqrt{\kappa_1}\hat X_{\mathrm{in,1}}
+\sqrt{\kappa_2}\hat X_{\mathrm{in,2}},\\
\dot{\hat Y}
&=
-\frac{\kappa}{2}\hat Y
-\Delta \hat X
-2g_x \hat Q_x
-2g_y \hat Q_y
+\sqrt{\kappa_{\mathrm{scatt}}}\,\hat Y_{\mathrm{tw}}
+\sqrt{\kappa_1}\hat Y_{\mathrm{in,1}}
+\sqrt{\kappa_2}\hat Y_{\mathrm{in,2}}.
\end{aligned}
\end{equation}
Here, \(\kappa=\kappa_1+\kappa_2+\kappa_{\mathrm{scatt}}\) is the total cavity linewidth, and \(g_j\) is the coherent-scattering optomechanical coupling rate of mechanical mode \(j\). Eq.~\ref{eq:opt_langevin} shows that the measured
phase-quadrature spectrum \(S_{YY}\) contains contributions
from all three mechanical modes. The coupling rates depend on the particle position \(x_0\) along the cavity axis, where \(x_0=0\) is defined at a standing-wave antinode. For the polarization used in our experiment, the linear coupling rates of the \(x\) and \(z\) modes are~\cite{DelicThesis}
\begin{equation}
g_x(x_0)
=
E_d k x_{\mathrm{zpf}}\sin(kx_0),
\qquad
g_z(x_0)
=
E_d\left(k-\frac{1}{z_R}\right)
z_{\mathrm{zpf}}\cos(kx_0),
\end{equation}
where \(k=2\pi/\lambda\) is the wave number, \(E_d=\alpha\epsilon_c\epsilon_{\mathrm{tw}}/2\hbar\) is the coherent-scattering drive amplitude, with \(\alpha\) the particle polarizability, \(\epsilon_c\) the single-photon cavity-field amplitude,
and \(\epsilon_{\mathrm{tw}}\) the tweezer-field amplitude at the particle. Here
\(x_{\mathrm{zpf}}\) and \(z_{\mathrm{zpf}}\) are the zero-point fluctuations of position and \(z_R\) is the Rayleigh range of the tweezer beam. The complementary position dependences imply that the \(x\)-mode coupling is maximal near a standing-wave node, whereas the \(z\)-mode coupling is maximal near an antinode. All optical input quadratures are taken to be mutually independent vacuum noises with symmetrized spectra \(1/2\).

The key simplification is to solve the coupled mechanical and optical equations only once, in terms of independent primitive noises. We define
\begin{equation}
\begin{aligned}
\vec n(\omega)
&=
\bigl(
\hat X_{\mathrm{in,1}},
\hat Y_{\mathrm{in,1}},
\hat X_{\mathrm{in,2}},
\hat Y_{\mathrm{in,2}},
\hat X_{\mathrm{tw}},
\hat Y_{\mathrm{tw}},
\hat P_{\mathrm{in}}^x,
\hat P_{\mathrm{in}}^y,
\hat P_{\mathrm{in}}^z,
\hat P_{\mathrm{rec}}^x,
\hat P_{\mathrm{rec}}^y,
\hat P_{\mathrm{rec}}^z
\bigr)_{\omega}^{\mathsf T},\\
\bar{\mathbf S}_n
&=
\mathrm{diag}
\left(
\frac{1}{2}\mathbf{I}_6,
\bar n_\text{th,x}+\frac{1}{2},
\bar n_\text{th,y}+\frac{1}{2},
\bar n_\text{th,z}+\frac{1}{2},
\frac{1}{2}\mathbf{I}_3
\right).
\end{aligned}
\end{equation}
Using the Fourier convention implicit in Eqs.~\eqref{eq:mech_langevin} and \eqref{eq:opt_langevin}, we introduce
\begin{equation}
\chi_j^{-1}(\omega)
=
\frac{\Omega_j^2-\omega^2-i\Gamma_j\omega}{\Omega_j},
\qquad
A(\omega)=\frac{\kappa}{2}-i\omega .
\end{equation}
The coupled equations can then be written compactly as
\begin{equation}\label{eq:matrix_model}
\mathbf M(\omega)
\begin{pmatrix}
\hat Q_x\\
\hat Q_y\\
\hat Q_z\\
\hat X\\
\hat Y
\end{pmatrix}
=
\mathbf B\vec n(\omega),
\end{equation}
with
\begin{equation}
\mathbf M(\omega)=
\begin{pmatrix}
\chi_x^{-1} & 0 & 0 & 2g_x & 0\\
0 & \chi_y^{-1} & 0 & 2g_y & 0\\
0 & 0 & \chi_z^{-1} & 0 & 2g_z\\
0 & 0 & -2g_z & A & -\Delta\\
2g_x & 2g_y & 0 & \Delta & A
\end{pmatrix},
\qquad
\mathbf B=
\begin{pmatrix}
\mathbf 0_{3\times6} & \mathbf B_{\mathrm{gas}} & \mathbf B_{\mathrm{rec}}\\
\mathbf B_{\mathrm{opt}} & \mathbf 0_{2\times3} & \mathbf 0_{2\times3}
\end{pmatrix}.
\end{equation}
where
\begin{equation}
\mathbf B_{\mathrm{gas}}
=
\begin{pmatrix}
\sqrt{2\Gamma_x} & 0 & 0\\
0 & \sqrt{2\Gamma_y} & 0\\
0 & 0 & \sqrt{2\Gamma_z}
\end{pmatrix},
\qquad
\mathbf B_{\mathrm{rec}}
=
\begin{pmatrix}
\sqrt{4\Gamma_{\mathrm{rec}}^x} & 0 & 0\\
0 & \sqrt{4\Gamma_{\mathrm{rec}}^y} & 0\\
0 & 0 & \sqrt{4\Gamma_{\mathrm{rec}}^z}
\end{pmatrix},
\end{equation}
and
\begin{equation}
\mathbf B_{\mathrm{opt}}
=
\begin{pmatrix}
\sqrt{\kappa_1} & 0 & \sqrt{\kappa_2} & 0 & \sqrt{\kappa_{\mathrm{scatt}}} & 0\\
0 & \sqrt{\kappa_1} & 0 & \sqrt{\kappa_2} & 0 & \sqrt{\kappa_{\mathrm{scatt}}}
\end{pmatrix}.
\end{equation}
The three column blocks of \(\mathbf B\) correspond to the six optical input quadratures, the three gas force noises, and the three unobserved recoil force noises, respectively.
This matrix form treats the mechanical motion and intracavity field on the same footing. It therefore retains the optical backaction and the correlations between mechanical motion and imprecision noise, while directly yielding the transfer functions needed for the measured output field.

The transfer matrix from the primitive noises to the intracavity variables is
\begin{equation}\label{eq:transfer_matrix}
\mathbf T(\omega)=\mathbf M^{-1}(\omega)\mathbf B .
\end{equation}
If \(\mathbf t_{Q_j}\) and \(\mathbf t_Y\) denote the rows of \(\mathbf T\) corresponding to \(\hat Q_j\) and \(\hat Y\), respectively, then
\begin{equation}
\hat Q_j(\omega)=\mathbf t_{Q_j}(\omega)\vec n(\omega),
\qquad
\hat Y(\omega)=\mathbf t_Y(\omega)\vec n(\omega).
\end{equation}
The measured output is obtained from the input-output relation at the detected mirror,
\begin{equation}
\hat Y_{\mathrm{out,2}}(\omega)
=
\hat Y_{\mathrm{in,2}}(\omega)
-
\sqrt{\kappa_2}\,\hat Y(\omega).
\end{equation}
Therefore the output phase quadrature is itself a linear projection of the primitive noise vector,
\begin{equation}\label{eq:yout_transfer}
\hat Y_{\mathrm{out,2}}(\omega)
=
\mathbf y_{\mathrm{out,2}}(\omega)\vec n(\omega),
\qquad
\mathbf y_{\mathrm{out,2}}(\omega)
=
\mathbf e_{Y_{\mathrm{in,2}}}
-
\sqrt{\kappa_2}\,\mathbf t_Y(\omega),
\end{equation}
where
\(\mathbf e_{Y_{\mathrm{in,2}}}=(0,0,0,1,0,0,0,0,0,0,0,0)\)
selects the vacuum phase noise entering through the detected mirror.

Finite detection efficiency is included as a loss channel at the final measurement stage. Accounting for loss through cavity port 1, the total detection efficiency is
\(\eta=\eta_{\mathrm{esc}}\eta_2
=\kappa_2\eta_2/(\kappa_1+\kappa_2+\kappa_{\mathrm{scatt}})
\simeq\eta_2/2\),
where \(\eta_2\) is the detection efficiency after port 2. Introducing an independent vacuum quadrature \(\hat Y_{\eta_2}\) with symmetrized spectrum \(1/2\), the detected photocurrent from port 2 is
\begin{equation}\label{eq:photocurrent_basic}
\hat I(\omega)
=
\sqrt{\eta_2}\,\hat Y_{\mathrm{out,2}}(\omega)
+
\sqrt{1-\eta_2}\,\hat Y_{\eta_2}(\omega).
\end{equation}
Equivalently, with the extended noise vector
\begin{equation}\label{eq:photocurrent_1}
\vec n_{\eta_2}(\omega)
=
\begin{pmatrix}
\vec n(\omega)\\
\hat Y_{\eta_2}(\omega)
\end{pmatrix},
\qquad
\bar{\mathbf S}_{n,\eta_2}
=
\mathrm{diag}\left(\bar{\mathbf S}_n,\frac{1}{2}\right),
\end{equation}
the photocurrent takes the compact form
\begin{equation}\label{eq:photocurrent_transfer}
\hat I(\omega)=\mathbf i(\omega)\vec n_{\eta_2}(\omega)
\end{equation}
with
\begin{equation}\label{eq:i_row}
\mathbf i(\omega)
=
\begin{pmatrix}
\sqrt{\eta_2}\,\mathbf y_{\mathrm{out,2}}(\omega) & \sqrt{1-\eta_2}
\end{pmatrix}.
\end{equation}
This is the central result of the continuous-measurement model. The detected current is a linear combination of independent optical vacuum noises, gas-induced thermal force noises, unobserved recoil-heating noises, and detection-loss vacuum noise. The weights in this linear combination are fixed by the coupled optomechanical response \(\mathbf M^{-1}(\omega)\).

Several quantities used in the analysis follow directly from Eq.~\eqref{eq:photocurrent_transfer}. The measured photocurrent spectrum is
\begin{equation}\label{eq:photocurrent_psd}
S_{II}(\omega)
=
\mathbf i(\omega)\bar{\mathbf S}_{n,\eta_2}\mathbf i^\dagger(\omega).
\end{equation}
The cross spectrum between the photocurrent and mechanical displacement of mode \(j\) is
\begin{equation}\label{eq:cross_spectrum}
S_{Q_j I}(\omega)
=
\mathbf t_{Q_j}^{(\eta_2)}(\omega)\bar{\mathbf S}_{n,\eta_2}\mathbf i^\dagger(\omega),
\qquad
\mathbf t_{Q_j}^{(\eta_2)}(\omega)
=
\begin{pmatrix}
\mathbf t_{Q_j}(\omega) & 0
\end{pmatrix}.
\end{equation}
Equations~\eqref{eq:photocurrent_psd} and \eqref{eq:cross_spectrum} provide the spectra needed to fit the experimental homodyne signal and construct the Wiener filters for each mechanical mode. Thus the full multimode measurement problem is reduced to a single frequency-domain transfer matrix.

\subsection{Estimation and calibration of conditional variance}\label{sec:state_reconstruction}

The Wiener filters and the parameters required for the conditional variances calibration are calculated from the fitted full frequency-domain model of Sec.~\ref{sec:matrix_model}. We describe below how the frequency-domain filters are designed and applied to the measured record to estimate the conditional variances.

For a measured photocurrent spectrum \(S_{II}(\omega)\), the optimal causal estimate of the position quadrature \(Q_j(\omega)\) is obtained with the filter\cite{mengmeasurementbased2022}
\begin{equation}\label{eq:wiener_causal}
\overrightarrow{H}_{Q_j}(\omega)
=
\frac{1}{M_I(\omega)}
\left[
\frac{S_{{Q_j}I}(\omega)}{M_I^*(\omega)}
\right]_+ .
\end{equation}
Here \(M_I(\omega)\) is the causal spectral factor of \(S_{II}(\omega)\), satisfying
\(S_{II}(\omega)=M_I(\omega)M_I^*(\omega)\). In the experimental analysis, both \(S_{II}(\omega)\) and the cross spectrum \(S_{{Q_j}I}(\omega)\) are obtained from the fitted full matrix model rather than from the simplified analytical limit above. The operation \([\cdots]_+\) keeps the causal part, so that the estimate at time \(t_0\) uses only the measurement record before \(t_0\).

The causal estimate alone does not provide direct experimental access to the conditional estimation error, \(\delta\mathbf r(t)=\mathbf r(t)-\overrightarrow{\mathbf r}(t)\), because the true mechanical trajectory \(\mathbf r(t)\) is not experimentally accessible. To obtain an experimentally accessible quantity related to this error, we additionally construct an anti-causal estimate \(\overleftarrow{\mathbf r}(t)\) from the same homodyne record, conditioned on the measurement record after time \(t_0\). The causal and anti-causal estimates can then be compared without knowledge of the true mechanical trajectory.

\begin{figure}[h]
\centering
\includegraphics[width=0.9\textwidth]{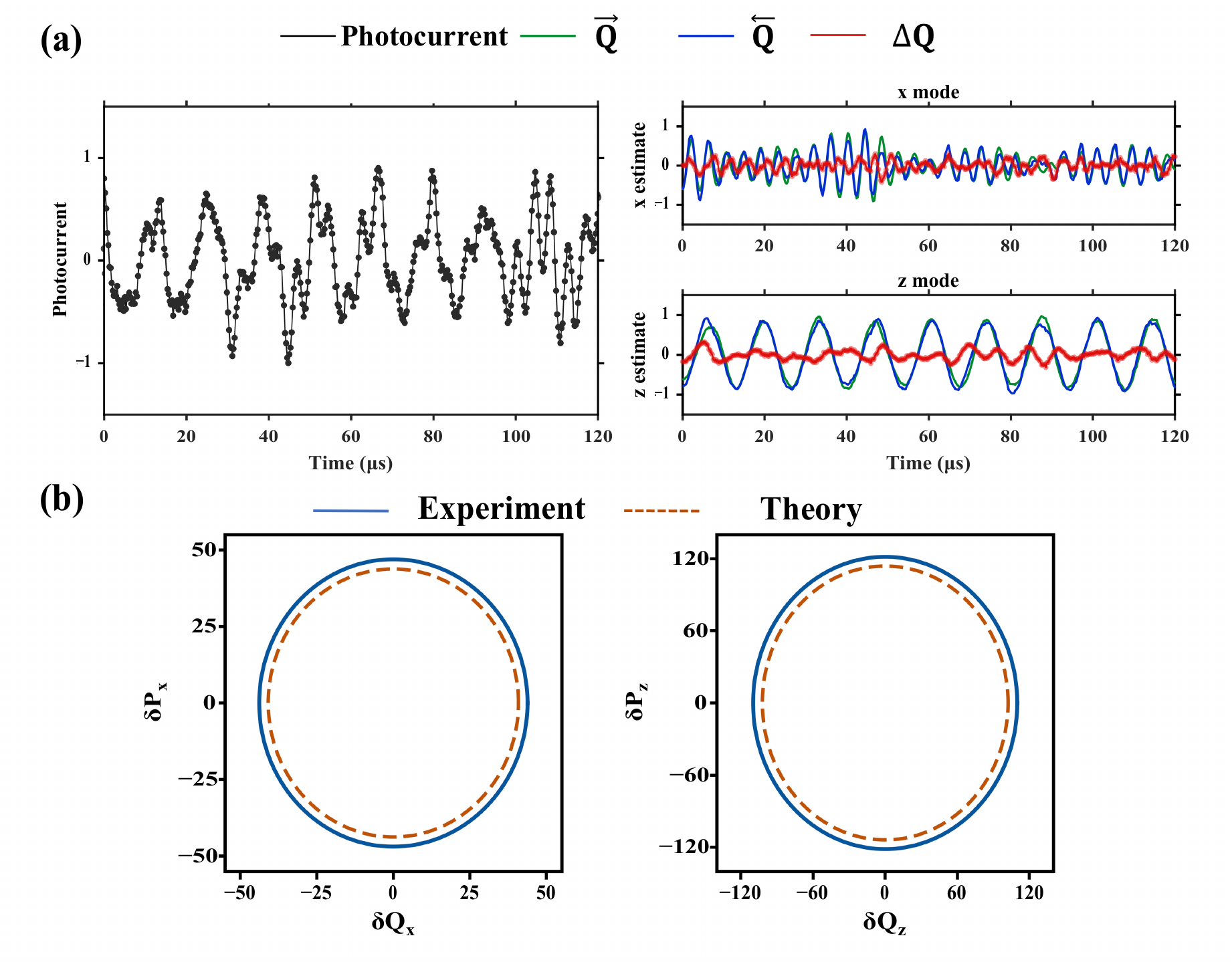}
\caption{Application of Wiener filters to a measured homodyne voltage record in Sec.~\ref{subsec2}.  
(\textbf{a}) Measured homodyne photocurrent (black) and the causal (green) and anti-causal (blue) position estimates for the $x$- and $z$-modes. The red curves show the relative estimates $\Delta Q_j$, obtained from the differences between the causal and anti-causal estimates.
(\textbf{b}) Phase-space contours of the calibrated conditional variances for the $x$-mode (left) and $z$-mode (right), comparing the experimental results (blue solid curves) with the theoretical predictions (orange dashed curves).}
\label{fig:wiener_filter}
\end{figure}

For the dimensionless momentum quadrature, \(P_j(\omega)=-(i\omega/\Omega_j)Q_j(\omega)\), and hence \(S_{P_j I}(\omega)=-(i\omega/\Omega_j)S_{Q_j I}(\omega)\). The causal and anti-causal Wiener filters for the position and momentum quadratures are
\begin{equation}\label{eq:wiener_filters}
\begin{aligned}
\overrightarrow{H}_{Q_j}(\omega)
&= \frac{1}{M_I(\omega)}
\left[
\frac{S_{Q_j I}(\omega)}{M_I^*(\omega)}
\right]_+,\\
\overrightarrow{H}_{P_j}(\omega)
&= \frac{1}{M_I(\omega)}
\left[
\frac{S_{P_j I}(\omega)}{M_I^*(\omega)}
\right]_+,\\
\overleftarrow{H}_{Q_j}(\omega)
&= \frac{1}{M_I^*(\omega)}
\left[
\frac{S_{Q_j I}(\omega)}{M_I(\omega)}
\right]_-,\\
\overleftarrow{H}_{P_j}(\omega)
&= \frac{1}{M_I^*(\omega)}
\left[
\frac{S_{P_j I}(\omega)}{M_I(\omega)}
\right]_- .
\end{aligned}
\end{equation}
Here \([\cdots]_-\) denotes the anti-causal component, corresponding to an estimate conditioned on the measurement record after \(t_0\). Their components are obtained by applying the corresponding
frequency-domain filters to the measured photocurrent,
\begin{equation}\label{eq:filtered_components}
\begin{aligned}
\overrightarrow{r}_a(t)
&=\mathcal F^{-1}\!\left[\overrightarrow{H}_a(\omega)I(\omega)\right],\\
\overleftarrow{r}_a(t)
&=\mathcal F^{-1}\!\left[\overleftarrow{H}_a(\omega)I(\omega)\right],
\end{aligned}
\end{equation}
For the two measured \(x\) and \(z\) modes, \(a\in\{Q_x,P_x,Q_z,P_z\}\) labels the four mechanical quadratures. We define
\begin{equation}\label{eq:relative_estimate}
\begin{aligned}
\Delta r_a(t)
&=\overrightarrow{r_a}(t)-\overleftarrow{ r_a}(t)\\
\end{aligned}
\end{equation}
The time series \(\Delta r_a(t)\) is then used to calculate the four relative-estimate quadrature variances, $ V_{\Delta r_a}=\operatorname{Var}(\Delta r_a) $. The variances provide the basis for inferring the corresponding conditional quadrature variances. Figure~\ref{fig:wiener_filter}(a) illustrates the measured photocurrent, the causal and anti-causal position estimates, and their differences for the $x$- and $z$-modes.

To relate the variance between the causal and anti-causal estimates to the conditional variance, we use the conditional estimation error defined above, \(\delta r_a=r_a-\overrightarrow{\hat r}_a\), and introduce the corresponding anti-causal estimation error, \(\overleftarrow{\delta r}_a=r_a-\overleftarrow{\hat r}_a\). The difference between the two estimates can then be written as \(\Delta r_a=\overleftarrow{\delta r}_a-\delta r_a\), giving
\begin{equation}
\label{eq:relative_variance_expansion}
\begin{aligned}
V_{\Delta r_a}
={}&2V_{\delta r_a}
+\left[
\operatorname{Var}(\overleftarrow{\delta r}_a)
-V_{\delta r_a}
\right]\\
&-2\operatorname{Cov}
\left(\delta r_a,
      \overleftarrow{\delta r}_a\right),
\end{aligned}
\end{equation}
where \(V_{\delta r_a}=\operatorname{Var}(\delta r_a)\) is the conditional variance. The second term accounts for the difference between the causal and anti-causal estimation-error variances, while the third term accounts for correlations between the two estimation errors. The simple factor-of-two relation is recovered when the causal and anti-causal estimation errors have equal variances and are uncorrelated. In the ideal single-mode limit with viscous damping and resonant bad-cavity readout, the two correction terms above become negligible, yielding \(V_{\Delta r_a}\simeq2V_{\delta r_a}\)~\cite{rossiobserving2019}.

Corrections to the factor-of-two relation arise in multimode measurements and detuned optomechanical systems~\cite{mengmeasurementbased2022,hatakeyama2026measurement}. In our experiment, the finite cavity response, dynamical backaction, and cavity-mediated coupling between the mechanical modes modify the relation between the relative-estimate and conditional variances. Following Ref.~\cite{mengmeasurementbased2022}, we parameterize these corrections as
\begin{equation}
\label{eq:calibration_relation}
V_{\Delta r_a}
=
2(1-F_a)V_{\delta r_a},
\end{equation}
where \(V_{\Delta r_a}=\operatorname{Var}(\Delta r_a)\) is the relative-estimate variance, \(V_{\delta r_a}\) is the conditional variance defined above, and \(F_a\) quantifies the departure from the ideal factor-of-two relation. The correction factor is obtained from the full theoretical model as
\begin{equation}
\label{eq:calibration_factor}
F_a
=
1-
\frac{V_{\Delta r_a}^{\mathrm{theory}}}
{2V_{\delta r_a}^{\mathrm{theory}}}.
\end{equation}
The conditional variance \(V_{\delta r_a}\) is then obtained directly from Eq.~\ref{eq:calibration_relation}. For the data set at $p=3.9\times10^{-3}~\mathrm{mbar}$,
the calibration factors obtained from the full model are
$F_{Q_x}=0.55$, $F_{P_x}=0.56$, $F_{Q_z}=0.18$, and $F_{P_z}=0.03$. The calibrated conditional variances are compared with the theoretical predictions in Fig.~\ref{fig:wiener_filter}(b), showing good agreement for both the $x$- and $z$-modes. Since the variance calibration can be implemented as a positive rescaling of each relative estimate, it preserves their correlation coefficients. Furthermore, the theoretical conditional states yield position correlation coefficients of $-0.048$, $-0.234$, and $-0.116$ at points (i)--(iii) in Fig.~3(c), respectively, in good agreement with the experimental relative estimates, with absolute deviations below $0.02$.

\subsection{Monte Carlo uncertainty propagation}\label{sec:uncertainty}
\begin{figure}[h]
\centering
\includegraphics[width=0.9\textwidth]{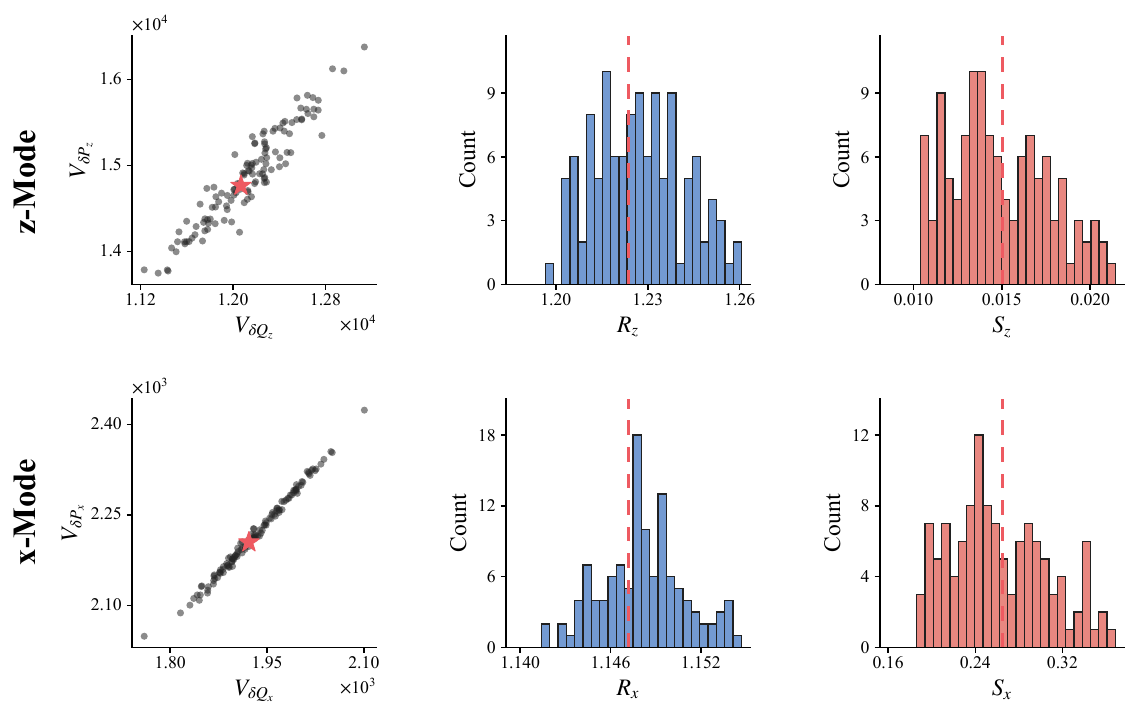}
\caption{Monte Carlo uncertainty propagation for the conditional variances and thermal squeezing parameters of the \(z\)-mode (top) and \(x\)-mode (bottom) in Sec.~\ref{subsec2}. The left panels show the distributions of \(V_{\delta Q_j}\) and \(V_{\delta P_j}\), with red stars marking the mean values. The middle and right panels show the corresponding distributions of \(R_j\) and \(S_j\), respectively. Red dashed lines indicate the mean values.}\label{fig6}
\end{figure}
The filter functions used for state estimation are constructed from the optomechanical parameters extracted by fitting the thermal PSD. The uncertainty in these parameters propagates into the estimated conditional-state variances. To quantify the influence of fitting uncertainties on the estimated conditional variances, we perform a Monte Carlo uncertainty propagation analysis.

The cavity decay rates, detection efficiency, recoil-heating rates, and
voltage-referred imprecision floor entering the spectral model were
determined independently and held fixed during the nonlinear least-squares
fit. Their values are summarized in
Table~\ref{tab:fixed_spectral_parameters}. Here,
\(S_{\mathrm{imp}}\) is the sum of the independently measured shot-noise
and electronic-noise contributions.

\begin{table}[h]
\centering
\small
\caption{Fixed parameters used in the spectral model and conditional-variance estimation.}
\label{tab:fixed_spectral_parameters}
\begin{tabular}{@{}ll@{\hspace{1.5em}}ll@{}}
\hline
Symbol & Value & Symbol & Value \\
\hline
\(\eta\) & \(0.078\)
& \(\Gamma_{\mathrm{rec}}^x/2\pi\) & \(4.4~\mathrm{kHz}\) \\

\(\kappa_1/2\pi\) & \(79~\mathrm{kHz}\)
& \(\Gamma_{\mathrm{rec}}^y/2\pi\) & \(19.8~\mathrm{kHz}\) \\

\(\kappa_2/2\pi\) & \(79~\mathrm{kHz}\)
& \(\Gamma_{\mathrm{rec}}^z/2\pi\) & \(37.0~\mathrm{kHz}\) \\

\(\kappa_{\mathrm{tot}}/2\pi\) & \(159~\mathrm{kHz}\)
& \(S_{\mathrm{imp}}\) & \(3.1\times10^{-13}~\mathrm{V^2/Hz}\) \\
\hline
\end{tabular}
\end{table}

The coupling rates \(g_i\), mechanical frequencies \(\Omega_i\), and cavity
detuning \(\Delta\) are extracted from the spectral fit. Because the
detuning strongly affects the spectral line shape, it is initialized at
\(\Delta_0/2\pi=250~\mathrm{kHz}\) and allowed to vary within
\(0.7\Delta_0\leq\Delta\leq1.3\Delta_0\), corresponding to
\(175\text{--}325~\mathrm{kHz}\). Treating \(\Delta\) as a fit parameter
also accounts for slow shifts of the Fabry--Pérot cavity resonance caused
by environmental temperature and pressure fluctuations during the
experiment. The measured \(1/f\) background is described by
\(S_{1/f}(\omega)=1/(a\omega^\alpha+b)\).

To propagate the fit uncertainty, the fitted optomechanical parameters are
sampled from normal distributions centered at their best-fit values, with
standard deviations determined from the nonlinear least-squares analysis.
We generate 120 parameter realizations in this way.

For each realization, the parameters are substituted into the causal and anti-causal Wiener filter functions in Eq.~\ref{eq:wiener_filters}, which are then applied to a reference spectrum calculated using the mean parameter values [Eq.~\ref{eq:photocurrent_psd}]. The resulting distributions of the calibrated conditional quadrature variances are shown in Fig.~\ref{fig6}, together with the corresponding distributions of \(R_j\) and \(S_j\). The Monte Carlo analysis yields \(R_x=\text{1.147}\pm\text{0.003}\) and \(S_x=\text{0.265}\pm\text{0.052}\) for the \(x\)-mode, and \(R_z=\text{1.224}\pm\text{0.015}\) and \(S_z=\text{0.015}\pm\text{0.003}\) for the \(z\)-mode, where the uncertainties represent one standard deviation.

\subsection{Estimation of unconditional phonon occupation}\label{sec:phonon_calibration}
\begin{figure}[h]
\centering
\includegraphics[width=0.8\textwidth]{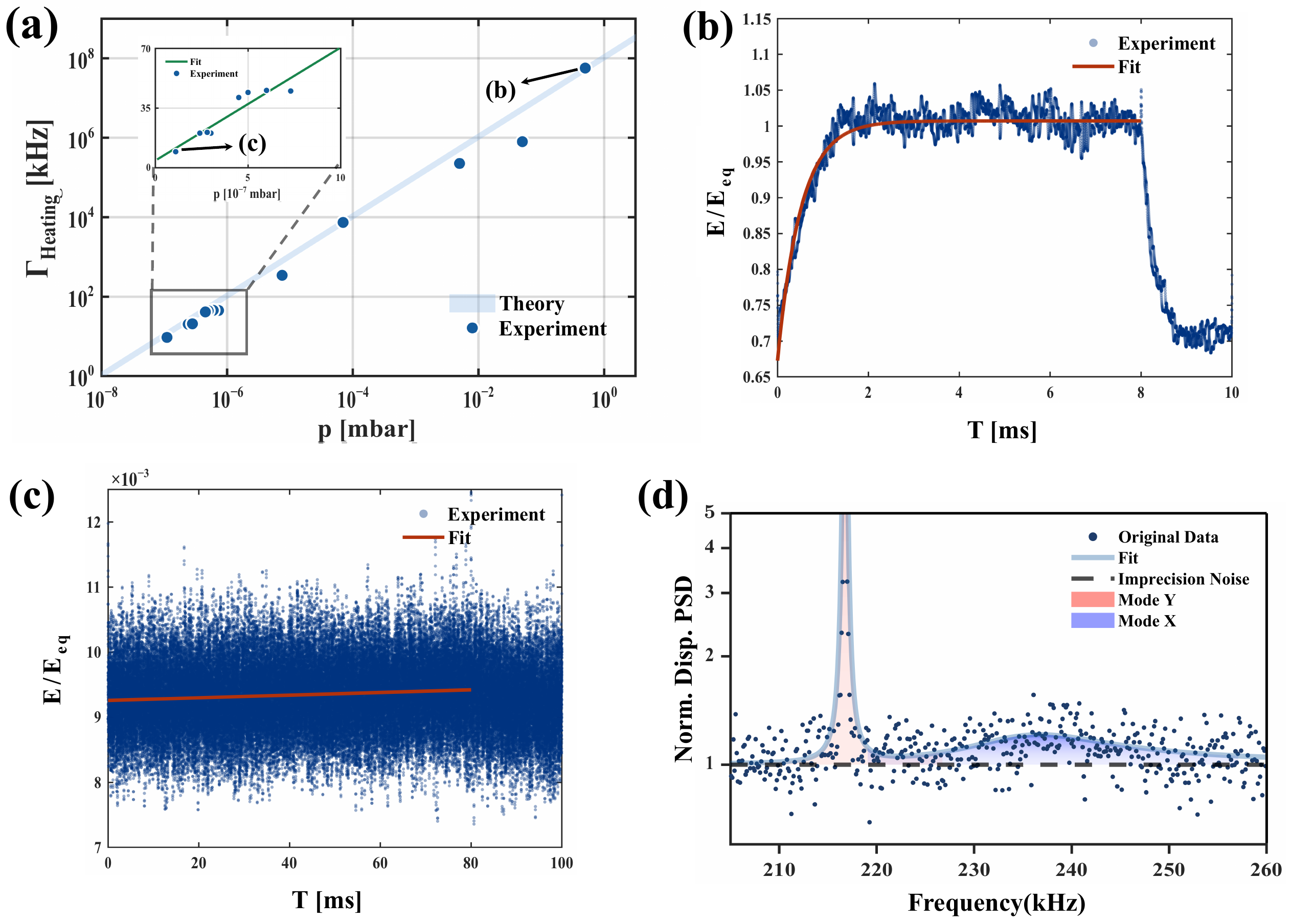}
\caption{Heating-rate measurement and phonon-number estimation for the x-mode. (\textbf{a}) Measured heating rates (blue circles) as the pressure is varied from \(0.5~\mathrm{mbar}\) to \(1\times10^{-7}~\mathrm{mbar}\). The blue shaded band shows the theoretical prediction. The uncertainty in pressure is dominated by the 20\% measurement uncertainty of the vacuum gauge (Agilent IMG-300 UHV), which contributes to both the experimental and theoretical uncertainty bands. The inset magnifies the data below \(1\times10^{-6}~\mathrm{mbar}\). The low-pressure intercept indicates that the recoil heating rate along the x-axis is below \(10~\mathrm{kHz}\). (\textbf{b}) Averaged energy relaxation at \(0.5~\mathrm{mbar}\), where the particle reaches thermal equilibrium within \(2~\mathrm{ms}\). (\textbf{c}) Averaged energy increase at \(1.1\times10^{-7}~\mathrm{mbar}\), where only the linear heating regime is observed. (\textbf{d}) Power spectral density of the x-mode at the same pressure in (c), used to extract the sideband-cooling rate.}\label{fig7}
\end{figure}

To validate the unconditional phonon occupations obtained from the full dynamical matrix of our system, which span five orders of magnitude, we additionally estimate the phonon number from the ratio of the heating and cooling rates using experimentally calibrated parameters,
\[
\bar n=\Gamma_\mathrm{heating}/\Gamma_\mathrm{cooling}.
\]
The heating rate was measured by repeatedly switching the parametric feedback cooling on and off for 600 cycles. After cooling was turned off, the mean mechanical energy followed
\begin{equation}\label{eq:energy_relaxation}
\begin{aligned}
\langle E\rangle = E_\mathrm{eq}+(E_\mathrm{cool}-E_\mathrm{eq})e^{-\gamma t},
\end{aligned}
\end{equation}
where \(E_\mathrm{eq}\) is the equilibrium energy set by the environment, \(E_\mathrm{cool}\) is the energy after feedback cooling, and \(\gamma\) is the total damping rate. At high pressure, the full relaxation curve can be recorded before the particle becomes unstable, allowing \(\gamma\) to be extracted from an exponential fit [Fig.~\ref{fig7}b].

At low pressure, stable trapping requires cooling to be restored before full thermal relaxation occurs. We therefore use the short-time heating regime, where \(E_\mathrm{eq}\gg E_\mathrm{cool}\), \(E_\mathrm{eq}=n_\mathrm{th}\hbar\Omega\), and \(t\ll1/\gamma\). In this limit, Eq.~\ref{eq:energy_relaxation} reduces to
\begin{equation}\label{eq:linear_heating}
\begin{aligned}
\langle E\rangle \approx E_\mathrm{cool}+\hbar\Omega\Gamma_\mathrm{heating}t .
\end{aligned}
\end{equation}
The heating rate can then be obtained from a linear fit to the early-time energy increase [Fig.~\ref{fig7}c]. Using this procedure, we measured \(\Gamma_\mathrm{heating}\) from \(0.5~\mathrm{mbar}\) down to \(1.1\times10^{-7}~\mathrm{mbar}\), as summarized in Fig.~\ref{fig7}a.

For the lowest-pressure condition used in the main experiment, \(p=1.1\times10^{-7}~\mathrm{mbar}\), the linear fit gives an x-mode total heating rate of \(\Gamma_\mathrm{heating}=7.9\pm0.3~\mathrm{kHz}\). The corresponding cooling rate is obtained from the fitted x-mode spectrum in Fig.~\ref{fig7}d, yielding \(\Gamma_\mathrm{cooling}=16.6\pm8.0~\mathrm{kHz}\). The phonon occupation is therefore estimated as
\[
\bar n_x=\Gamma_\mathrm{heating}/\Gamma_\mathrm{cooling}=0.48\pm0.23,
\]
consistent with the value \(n_x^\mathrm{mat}=0.65\) obtained from the full matrix simulation.

\begin{backmatter}
\bmsection{Funding}
Natural Science Foundation of Zhejiang Province (LZ24A040001, LD22F050002); National Natural Science Foundation of China (11304282, 61601405, 12374335, 62205290); National Key Research and Development Program of China (2024YFA1408900); Fundamental Research Funds for the Central Universities (226-2024-00018); Quantum Science and Technology-National Science and Technology Major Project (2024ZD0302200); Zhejiang Provincial Natural Science Foundation of China under Grant No.Z27A040018; Fundamental Research Funds for the Central Universities 226-2025-00079, Zhejiang University.

\bmsection{Acknowledgments}
C.M. and N.L. conceived the project. J.L. and Y.L. performed the experiments. J.L., H.C., and C.M. led the theoretical and numerical analysis. C.L. and H.H. supervised the research. J.L., H.C., N.L., and C.M. wrote the paper. All authors discussed the results and contributed to the development of the manuscript. The authors gratefully acknowledge Zhejiang Lab for providing the instrumentation(Rohde\&Schwarz, SMA100B, Zurich Instruments, MFLI, G\&H, 3080) used in this study. This work was also supported by the C. N. Yang Institute for Mathematics and Fundamental Physics.

\bmsection{Disclosures}
The authors declare no conflicts of interest.

\bmsection{Data availability}
Data underlying the results presented in this paper are available from the corresponding authors upon reasonable request.
\end{backmatter}

\bibliography{reference}

\begin{thebibliography}{10}
\newcommand{\enquote}[1]{``#1''}

\bibitem{monteiroforce2020a}
F.~Monteiro, W.~Li, G.~Afek, \emph{et~al.}, \enquote{Force and acceleration sensing with optically levitated nanogram masses at microkelvin temperatures,} {\protect\JournalTitle{Phys. Rev. A}} \textbf{101}, 053835 (2020).

\bibitem{reimannghz2018}
R.~Reimann, M.~Doderer, E.~Hebestreit, \emph{et~al.}, \enquote{Ghz rotation of an optically trapped nanoparticle in vacuum,} {\protect\JournalTitle{Phys. Rev. Lett.}} \textbf{121}, 033602 (2018).

\bibitem{hoangtorsional2016b}
T.~M. Hoang, Y.~Ma, J.~Ahn, \emph{et~al.}, \enquote{Torsional optomechanics of a levitated nonspherical nanoparticle,} {\protect\JournalTitle{Phys. Rev. Lett.}} \textbf{117}, 123604 (2016).

\bibitem{gosling2024}
J.~M.~H. Gosling, A.~Pontin, J.~H. Iacoponi, \emph{et~al.}, \enquote{Sensing directional noise baths in levitated optomechanics,} {\protect\JournalTitle{Physical Review Research}} \textbf{6}, 013129 (2024).

\bibitem{monteirosearch2020}
F.~Monteiro, G.~Afek, D.~Carney, \emph{et~al.}, \enquote{Search for composite dark matter with optically levitated sensors,} {\protect\JournalTitle{Phys. Rev. Lett.}} \textbf{125}, 181102 (2020).

\bibitem{aggarwalsearching2022}
N.~Aggarwal, G.~P. Winstone, M.~Teo, \emph{et~al.}, \enquote{Searching for new physics with a levitated-sensor-based gravitational-wave detector,} {\protect\JournalTitle{Phys. Rev. Lett.}} \textbf{128}, 111101 (2022).

\bibitem{pedernalesenhancing2022}
J.~S. Pedernales, K.~Streltsov, and M.~B. Plenio, \enquote{Enhancing gravitational interaction between quantum systems by a massive mediator,} {\protect\JournalTitle{Phys. Rev. Lett.}} \textbf{128}, 110401 (2022).

\bibitem{fuchsmeasuring2024a}
T.~M. Fuchs, D.~G. Uitenbroek, J.~Plugge, \emph{et~al.}, \enquote{Measuring gravity with milligram levitated masses,} {\protect\JournalTitle{Science Advances}} \textbf{10}, eadk2949 (2024).

\bibitem{delicCoolingLevitatedNanoparticle2020}
U.~Deli{\'c}, M.~Reisenbauer, K.~Dare, \emph{et~al.}, \enquote{Cooling of a levitated nanoparticle to the motional quantum ground state,} {\protect\JournalTitle{Science}} \textbf{367}, 892--895 (2020).

\bibitem{magrinirealtime2021}
L.~Magrini, P.~Rosenzweig, C.~Bach, \emph{et~al.}, \enquote{Real-time optimal quantum control of mechanical motion at room temperature,} {\protect\JournalTitle{Nature}} \textbf{595}, 373--377 (2021).

\bibitem{tebbenjohannsquantum2021a}
F.~Tebbenjohanns, M.~L. Mattana, M.~Rossi, \emph{et~al.}, \enquote{Quantum control of a nanoparticle optically levitated in cryogenic free space,} {\protect\JournalTitle{Nature}} \textbf{595}, 378--382 (2021).

\bibitem{piotrowskisimultaneous2023}
J.~Piotrowski, D.~Windey, J.~Vijayan, \emph{et~al.}, \enquote{Simultaneous ground-state cooling of two mechanical modes of a levitated nanoparticle,} {\protect\JournalTitle{Nat. Phys.}} \textbf{19}, 1009--1013 (2023).

\bibitem{kambananoscale2023a}
M.~Kamba, R.~Shimizu, and K.~Aikawa, \enquote{Nanoscale feedback control of six degrees of freedom of a near-sphere,} {\protect\JournalTitle{Nat Commun}} \textbf{14}, 7943 (2023).

\bibitem{pontinsimultaneous2023}
A.~Pontin, H.~Fu, M.~Toro{\v s}, \emph{et~al.}, \enquote{Simultaneous cavity cooling of all six degrees of freedom of a levitated nanoparticle,} {\protect\JournalTitle{Nat. Phys.}} \textbf{19}, 1003--1008 (2023).

\bibitem{daniahighpurity2025}
L.~Dania, O.~S. Kremer, J.~Piotrowski, \emph{et~al.}, \enquote{High-purity quantum optomechanics at room temperature,} {\protect\JournalTitle{Nat. Phys.}} \textbf{21}, 1603--1608 (2025).

\bibitem{troyerquantum2026}
S.~Troyer, F.~Fechtel, L.~Hummer, \emph{et~al.}, \enquote{Quantum ground-state cooling of two librational modes of a nanorotor,} {\protect\JournalTitle{Nat. Phys.}} \textbf{22}, 584--590 (2026).

\bibitem{deplanohigh2025}
Q.~Deplano, A.~Pontin, A.~Ranfagni, \emph{et~al.}, \enquote{High purity two-dimensional levitated mechanical oscillator,} {\protect\JournalTitle{Nat. Commun.}} \textbf{16}, 4215 (2025).

\bibitem{wollmanquantum2015}
E.~E. Wollman, C.~U. Lei, A.~J. Weinstein, \emph{et~al.}, \enquote{Quantum squeezing of motion in a mechanical resonator,} {\protect\JournalTitle{Science}} \textbf{349}, 952--955 (2015).

\bibitem{pirkkalainensqueezing2015}
J.-M. Pirkkalainen, E.~Damsk{\"a}gg, M.~Brandt, \emph{et~al.}, \enquote{Squeezing of quantum noise of motion in a micromechanical resonator,} {\protect\JournalTitle{Phys. Rev. Lett.}} \textbf{115}, 243601 (2015).

\bibitem{rossiquantum2024a}
M.~Rossi, A.~Militaru, N.~C. Zambon, \emph{et~al.}, \enquote{Quantum delocalization of a levitated nanoparticle,} {\protect\JournalTitle{Phys. Rev. Lett.}} \textbf{135}, 083601 (2025).

\bibitem{kambaquantum2025}
M.~Kamba, N.~Hara, and K.~Aikawa, \enquote{Quantum squeezing of a levitated nanomechanical oscillator,} {\protect\JournalTitle{Science}} \textbf{389}, 1225--1228 (2025).

\bibitem{Marocco2026}
G.~Marocco, D.~C. Moore, and D.~Carney, \enquote{Three-dimensional squeezing of optically levitated nanospheres,} {\protect\JournalTitle{Physical Review A}} \textbf{114}, 013504 (2026).

\bibitem{ockeloenkorppistabilized2018}
C.~F. Ockeloen-Korppi, E.~Damsk{\"a}gg, J.-M. Pirkkalainen, \emph{et~al.}, \enquote{Stabilized entanglement of massive mechanical oscillators,} {\protect\JournalTitle{Nature}} \textbf{556}, 478--482 (2018).

\bibitem{kotlerdirect2021}
S.~Kotler, G.~A. Peterson, E.~Shojaee, \emph{et~al.}, \enquote{Direct observation of deterministic macroscopic entanglement,} {\protect\JournalTitle{Science}} \textbf{372}, 622--625 (2021).

\bibitem{ockeloenkorppiquantum2016}
C.~F. Ockeloen-Korppi, E.~Damsk{\"a}gg, J.-M. Pirkkalainen, \emph{et~al.}, \enquote{Quantum backaction evading measurement of collective mechanical modes,} {\protect\JournalTitle{Physical Review Letters}} \textbf{117}, 140401 (2016).

\bibitem{TwoModePhononLaser2026}
K.~Zhang, K.~Xiao, M.~Bhattacharya, and A.~N. Vamivakas, \enquote{A two-mode thermomechanically squeezed phonon laser,} {\protect\JournalTitle{Nature Communications}} \textbf{17}, 2882 (2026).

\bibitem{Pontin2016}
A.~Pontin, M.~Bonaldi, A.~Borrielli, \emph{et~al.}, \enquote{Dynamical two-mode squeezing of thermal fluctuations in a cavity optomechanical system,} {\protect\JournalTitle{Physical Review Letters}} \textbf{116}, 103601 (2016).

\bibitem{Mahboob2014}
I.~Mahboob, H.~Okamoto, K.~Onomitsu, and H.~Yamaguchi, \enquote{Two-mode thermal-noise squeezing in an electromechanical resonator,} {\protect\JournalTitle{Physical Review Letters}} \textbf{113}, 167203 (2014).

\bibitem{dohertyfeedback1999b}
A.~C. Doherty and K.~Jacobs, \enquote{Feedback control of quantum systems using continuous state estimation,} {\protect\JournalTitle{Phys. Rev. A}} \textbf{60}, 2700--2711 (1999).

\bibitem{mengmechanical2020}
C.~Meng, G.~A. Brawley, J.~S. Bennett, \emph{et~al.}, \enquote{Mechanical squeezing via fast continuous measurement,} {\protect\JournalTitle{Phys. Rev. Lett.}} \textbf{125}, 043604 (2020).

\bibitem{laneconditional2025}
B.~B. Lane, J.~Chen, R.~E. Pagano, \emph{et~al.}, \enquote{Conditional squeezing of a mechanical oscillator approaching the quantum regime,} {\protect\JournalTitle{Nat. Phys.}}  (2026).

\bibitem{mengmeasurementbased2022}
C.~Meng, G.~A. Brawley, S.~Khademi, \emph{et~al.}, \enquote{Measurement-based preparation of multimode mechanical states,} {\protect\JournalTitle{Science Advances}} \textbf{8}, eabm7585 (2022).

\bibitem{Delic2019}
U.~Deli{\'c}, M.~Reisenbauer, D.~Grass, \emph{et~al.}, \enquote{Cavity cooling of a levitated nanosphere by coherent scattering,} {\protect\JournalTitle{Physical Review Letters}} \textbf{122}, 123602 (2019).

\bibitem{Windey2019}
D.~Windey, C.~Gonzalez-Ballestero, P.~Maurer, \emph{et~al.}, \enquote{Cavity-based 3d cooling of a levitated nanoparticle via coherent scattering,} {\protect\JournalTitle{Physical Review Letters}} \textbf{122}, 123601 (2019).

\bibitem{rossiobserving2019}
M.~Rossi, D.~Mason, J.~Chen, and A.~Schliesser, \enquote{Observing and verifying the quantum trajectory of a mechanical resonator,} {\protect\JournalTitle{Phys. Rev. Lett.}} \textbf{123}, 163601 (2019).

\bibitem{winklersteadystate2025}
K.~Winkler, A.~V. Zasedatelev, B.~A. Stickler, \emph{et~al.}, \enquote{Steady-state entanglement of interacting masses in free space through optimal feedback control,} {\protect\JournalTitle{Phys. Rev. Res.}} \textbf{7}, 043298 (2025).

\bibitem{hatakeyama2026measurement}
K.~Hatakeyama, R.~Fukuzumi, A.~Matsumura, \emph{et~al.}, \enquote{Measurement-based estimation of causal conditional variances and its applications to macroscopic quantum phenomena,} {\protect\JournalTitle{Phys. Rev. A}} \textbf{114}, 032403 (2026).

\bibitem{Rashid2016ThermalSqueezed}
M.~Rashid, T.~Tufarelli, J.~Bateman, \emph{et~al.}, \enquote{Experimental realization of a thermal squeezed state of levitated optomechanics,} {\protect\JournalTitle{Physical Review Letters}} \textbf{117}, 273601 (2016).

\bibitem{mengenhancement}
C.~Meng and W.~P. Bowen, \enquote{Mechanical squeezing via feedback control,} {\protect\JournalTitle{npj Quantum Inf.}} \textbf{12}, 206 (2026).

\bibitem{mikigenerating2023}
D.~Miki, N.~Matsumoto, A.~Matsumura, \emph{et~al.}, \enquote{Generating quantum entanglement between macroscopic objects with continuous measurement and feedback control,} {\protect\JournalTitle{Phys. Rev. A}} \textbf{107}, 032410 (2023).

\bibitem{Simon2000}
R.~Simon, \enquote{Peres-horodecki separability criterion for continuous variable systems,} {\protect\JournalTitle{Physical Review Letters}} \textbf{84}, 2726--2729 (2000).

\bibitem{Butaite2024PhotonEfficient}
U.~G. B{\={u}}tait{\.{e}}, C.~Sharp, M.~Horodynski, \emph{et~al.}, \enquote{Photon-efficient optical tweezers via wavefront shaping,} {\protect\JournalTitle{Science Advances}} \textbf{10}, eadi7792 (2024).

\bibitem{Kleine2025WavefrontShaping}
M.~Kleine, M.~Horodynski, S.~Rotter, \emph{et~al.}, \enquote{Wavefront shaping of scattering forces enhances optical trapping of levitated nanoparticles,} {\protect\JournalTitle{Nature Communications}} \textbf{16}, 11588 (2025).

\bibitem{DelicThesis}
U.~Deli{\'c}, \enquote{Cavity cooling by coherent scattering of a levitated nanosphere in vacuum,} Ph.D. thesis, University of Vienna (2019).

\end{thebibliography}

\end{document}